\RequirePackage{fix-cm}
\documentclass[journal=jctcce,manuscript=article,layout=twocolumn]{achemso}
\setkeys{acs}{keywords = true, usetitle = true, doi = true}
\SectionNumbersOn

\usepackage[T1]{fontenc}
\usepackage{microtype}
\usepackage{graphicx,amsmath,mathtools}
\graphicspath{{./}{figs/}}
\usepackage{booktabs,array,multirow,tabularx,longtable}
\usepackage{float,placeins,needspace,xspace}
\usepackage{xcolor}
\usepackage[hidelinks]{hyperref}

\makeatletter
\renewcommand\section{\@startsection{section}{1}{\z@}%
  {-3.0ex \@plus -0.8ex \@minus -.2ex}%
  {1.4ex \@plus .2ex}%
  {\normalfont\large\bfseries\raggedright}}
\renewcommand\subsection{\@startsection{subsection}{2}{\z@}%
  {-2.4ex \@plus -0.6ex \@minus -.2ex}%
  {1.0ex \@plus .2ex}%
  {\normalfont\normalsize\bfseries\raggedright}}
\newcommand{\@arxivabstract}{}
\newcommand{\arxivabstract}[1]{\gdef\@arxivabstract{#1}}
\g@addto@macro\@maketitle{%
  \begin{center}
    \begin{minipage}{0.96\textwidth}
      \vspace{-0.4em}
      \noindent\rule{\linewidth}{0.4pt}\par\vspace{0.5em}
      {\small\textbf{Abstract}\par\vspace{0.25em}
      \noindent\@arxivabstract\par\vspace{0.45em}
      \par}
      \vspace{0.45em}\noindent\rule{\linewidth}{0.4pt}
    \end{minipage}
  \end{center}
  \vspace{0.4em}
}
\makeatother

\newcommand{\dptb}{DeePTB\xspace}
\newcommand{\pilot}{DeePTB-Pilot\xspace}

\author{Yitian Yang}
\affiliation{School of Physics, Southeast University, Nanjing 210096, China}

\author{Jijie Zou}
\affiliation{Centre for Nanoscale Science and Technology, Academy for Advanced Interdisciplinary Studies, Peking University, Beijing 100871, China}

\author{Zhanghao Zhouyin}
\affiliation{Department of Physics, McGill University, Montreal, Quebec H3A 2T8, Canada}

\author{Guanghui Wang}
\affiliation{School of Artificial Intelligence and Data Science, University of Science and Technology of China, Hefei 230026, China}
\alsoaffiliation{Suzhou Institute for Advanced Research, University of Science and Technology of China, Suzhou 215123, China}

\author{\texorpdfstring{\\}{}Ke Xia}
\affiliation{School of Physics, Southeast University, Nanjing 210096, China}
\email{kexia@seu.edu.cn}

\author{Qiangqiang Gu}
\affiliation{School of Artificial Intelligence and Data Science, University of Science and Technology of China, Hefei 230026, China}
\alsoaffiliation{Suzhou Institute for Advanced Research, University of Science and Technology of China, Suzhou 215123, China}
\alsoaffiliation{Suzhou Big Data \& AI Research and Engineering Center, Suzhou 215123, China}
\email{guqq@ustc.edu.cn}

\title{Self-Iterating Scientific Agent for Electronic-Structure and Quantum-Transport Research: Chirality-Wide Case Study on Carbon Nanotubes}


\arxivabstract{Multi-stage electronic-structure and quantum-transport simulations demand continuous coordination across calculation, physical diagnosis, parameter refinement, and theoretical interpretation, yet existing workflows still rely on brittle manual scripting and expert intervention to prevent numerical silent failures across heterogeneous codes.  Here, we present DeePTB-Pilot, a host-decoupled, self-iterating scientific agent that separates research-intent-driven workflow synthesis, composable atomic tools, a persistent local and remote execution harness, and diagnostic metacognitive control with retrieval-augmented domain knowledge from the underlying reasoning runtime, supporting both standalone deployment and native integration with general-purpose agents.  We evaluate DeePTB-Pilot on chirality-wide electronic and transport simulations of single-walled carbon nanotubes (CNTs), where despite monoelemental composition, varying chiral geometry spans metallic, narrow-gap quasi-metallic, and semiconducting regimes whose near-Fermi properties are acutely sensitive to reciprocal-space sampling, smearing, structural relaxation, and surrogate-model fidelity.  Coupling machine-learning interatomic potentials and electronic Hamiltonians with nonequilibrium Green's function transport, DeePTB-Pilot coordinates first-principles model construction, structure-specific band-edge k-grid refinement, electrode and self-energy transport diagnostics, and scaling-law benchmarking against analytic theory.  Across 569 CNTs that exhaustively sample small diameters and extend into the large-diameter convergence regime, the resulting chirality-wide atlas resolves how geometry, relaxation, axial strain, and thermal disorder jointly govern family-dependent band gaps, relaxation-induced family reversal, opposing armchair versus gapped thermal conductance trends, and signed piezoresistive strain contrasts.  Together, these results establish a transferable blueprint for evidence-driven scientific agents across low-tolerance physical simulations.}

\begin{document}

\section{Introduction}

Electronic-structure and quantum-transport simulations for materials and devices advance through an iterative cycle of calculation, physical diagnosis, numerical refinement, and theoretical interpretation.  While routine single-point band calculations can be scripted, resolving realistic device-level properties, including off-$\Gamma$ band edges, relaxation-sensitive gaps, and coherent quantum transport across electrode-matched device supercells, thermal atomic ensembles, and strained geometries, demands tightly coupled first-principles, machine-learning, and nonequilibrium Green's function (NEGF) solvers.  Unlike conventional software workflows where errors surface as runtime crashes, such simulations are acutely vulnerable to \emph{silent failures}, in which runs terminate cleanly yet yield qualitatively wrong physics when reciprocal-space sampling, electronic smearing, structural relaxation, or Hamiltonian fidelity drift, with millielectronvolt-scale electronic errors amplified exponentially in near-Fermi transmission and conductance.  Closing this diagnostic loop across heterogeneous codes and distributed high-performance computing (HPC) clusters still relies on brittle manual scripting and repeated expert intervention.

In response, large language model (LLM) scientific agents have emerged to bring autonomous reasoning and adaptive decision-making into scientific research, advancing rapidly across three complementary waves, as reviewed in recent methodological and materials-informatics surveys\cite{feng2026agentic,li2026agentic}.  Early tool-augmented agents established the paradigm of coupling LLMs with domain software and databases for autonomous chemical research and porous-crystal discovery\cite{boiko2023coscientist,bran2024chemcrow,kang2024chatmof}.  Building on this foundation, multi-agent frameworks extended automation into atomistic modeling, quantum chemistry, periodic density functional theory (DFT), and coupled DFT and machine-learning-potential (MLP) workflows\cite{ghafarollahi2025atomagents,zou2025elagente,vriza2026lammpsagents,rothfarb2026catalyst,liu2026masgent}.  More recently, standardized Model Context Protocol (MCP) interfaces\cite{liu2025vaspilot,miao2026paper2agent}, general-purpose agent runtimes equipped with domain-specific skills\cite{ding2026openclaw,deng2026atomisticskills}, persistent simulation harnesses\cite{meng2026fermilink}, and cloud-scale agentic infrastructures\cite{zhang2026bohrium} have promoted decoupled, reproducible scientific tooling, while closed-loop discovery and evolutionary coding frameworks\cite{swanson2025virtuallab,gottweis2026coscientist,lu2026aiscientist,novikov2025alphaevolve,zhang2026darwingodel} have demonstrated iterative hypothesis generation and code refinement.  Bringing these two trajectories together, by uniting modular, provenance-preserving simulation harnesses with closed-loop refinement driven directly by physical observables and numerical diagnostics, remains a central challenge for multi-stage electronic-structure and quantum-transport research, where silent failures can propagate across coupled modeling stages.

Here, we present DeePTB-Pilot, an instantiation of a general, self-iterating scientific-agent paradigm for multi-stage materials and device simulations.  Rather than constructing a monolithic, domain-locked system, DeePTB-Pilot decouples research-intent-driven workflow synthesis, composable atomic tools, an evidence-driven hybrid HPC harness, and diagnostic metacognitive control, supported by retrieval-augmented domain knowledge\cite{lewis2020rag}, from the underlying reasoning host.  This architecture supports both standalone service deployment and native integration within general-purpose coding agents, allowing advances in frontier agent capabilities to translate directly into stronger scientific execution.  Applying this paradigm to large-scale, high-throughput quantum transport across realistic device geometries, strain states, and finite-temperature ensembles poses an intrinsically demanding multi-stage challenge.  Given the prohibitive cost of direct DFT at these scales, such investigations must couple machine-learning interatomic potentials such as DeePMD\cite{zhang2018deep} with deep-learning electronic Hamiltonians such as DeePTB\cite{gu2024deeptb} to drive coherent DPNEGF simulations\cite{zou2025dpnegf}, requiring strict consistency across orbital bases, electrode-channel interfaces, and model fidelity so that upstream errors do not cascade into transport.  We evaluate DeePTB-Pilot under these conditions through a chirality-wide investigation of single-walled carbon nanotubes (CNTs) across chiral indices, diameter, relaxation, strain, and temperature\cite{ijima1991helical,hamada1992new,saito1998physical,kane1997size,yang1999strain,minot2003strain,cullinan2010sensors}.  Although monoelemental carbon appears compositionally simple, chirality-wide CNT simulation spans metallic, narrow-gap quasi-metallic, and semiconducting regimes across shifting band-edge wave vectors and commensurate cell sizes, in contrast to uniformly gapped $\mathrm{MoS_2}$ nanotubes\cite{huang2025atlas}.  This chirality-driven electronic diversity makes reference k-point sampling, electronic smearing, dual-model accuracy, and near-Fermi conductance acutely sensitive to error, providing an exacting proving ground for evidence-driven agentic computation.

Evaluating DeePTB-Pilot on this proving ground, we verify functional coverage across the full electronic-structure and quantum-transport tool stack and demonstrate four research workflows spanning first-principles model construction, selective band-edge refinement, quantum-transport diagnostics, and literature-grounded scaling-law selection.  Applying this unified workflow across 569 CNTs that exhaustively sample the small-diameter curvature-dominated regime and extend into large diameters where chirality-dependent trends converge, we resolve how chirality, structural relaxation, axial strain, and thermal disorder jointly govern family-dependent band gaps, coherent conductance, and piezoresistive strain sensitivity.  More broadly, by deriving these interpretable structure--property relationships through multi-scale execution and diagnostic feedback, this work establishes a transferable, host-decoupled blueprint for evidence-driven scientific agents across low-tolerance physical simulations.

\section{Methods}
\label{sec:design}

\subsection{Host-decoupled architecture, workflow governance, and composable tool substrate}

\begin{figure*}[!tbp]
  \centering
  \includegraphics[width=0.94\textwidth,height=0.50\textheight,keepaspectratio]{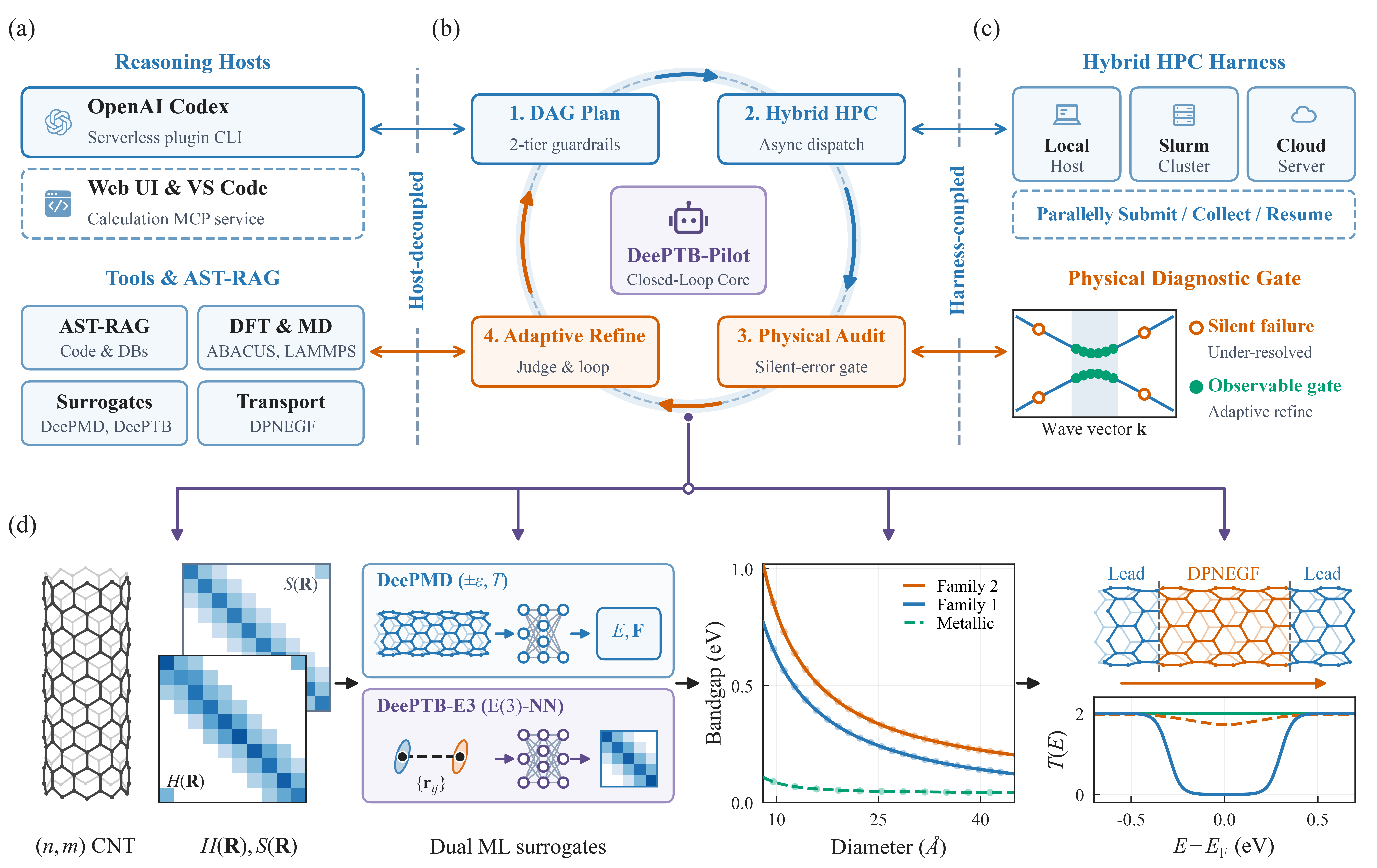}
  \caption{Host-decoupled architecture of \pilot and multi-scale CNT simulation workflow.  (a) Reasoning interfaces comprise a serverless OpenAI Codex plugin CLI and web or VS Code access through a Calculation MCP service.  The tool substrate combines AST-aware retrieval from code and databases, ABACUS and LAMMPS calculations, DeePMD and DeePTB surrogates, and DPNEGF transport.  (b) The closed-loop core links DAG planning with two-tier guardrails, asynchronous hybrid HPC dispatch, physical auditing, and adaptive refinement through judgment and renewed iteration.  (c) The execution harness supports parallel task submission, result collection, and workflow resumption across local hosts, Slurm clusters, and cloud servers.  The physical diagnostic gate illustrates how coarse sampling (orange open circles) can miss band extrema and how local refinement (green filled circles) improves observable resolution.  (d) The CNT workflow connects structures and reference Hamiltonian and overlap matrices, $H(\mathbf{R})$ and $S(\mathbf{R})$, to dual surrogates, family-dependent band-gap trends, and lead--channel--lead transmission.  DeePMD supplies energies and forces for strain and thermal sampling; DeePTB-E3 predicts electronic Hamiltonians.  The band-gap markers and curves and the transmission curves are schematic illustrations.}
  \label{fig:architecture}
\end{figure*}

Multi-stage electronic-structure and quantum-transport simulations require isolating high-level scientific reasoning from deterministic domain execution so that long computational campaigns remain auditable and reproducible.  To achieve this, \pilot adopts a host-decoupled architecture in which research-intent-driven workflow synthesis, composable atomic tools and domain knowledge, a persistent hybrid HPC harness, and diagnostic metacognitive control operate independently of the upper reasoning host (Figure~\ref{fig:architecture}).  This modular boundary supports two deployment modes over the same scientific substrate.  A service-backed mode exposes session-isolated workspaces and computational tools through an application backend and a Calculation MCP server to web, code-editor, and protocol-connected clients, whereas a serverless plugin mode runs the workflow engine, knowledge base, artifact registry, and job runner natively inside a general-purpose coding agent workspace such as Codex (Figure~\ref{fig:architecture}(a)).  Advances in frontier agent reasoning thus transfer directly into scientific execution while domain safeguards remain intact (Supporting Information Sections~S11 and S12).

Within this architecture, a high-level research objective initiates intent-driven workflow synthesis rather than unguarded script execution.  From the available structures, target observables, and computing profiles, \pilot infers prerequisite intermediate calculations and compiles them into an explicit directed acyclic graph (DAG) with declared inputs, outputs, and dependencies (Figure~\ref{fig:architecture}(b)).  To intercept silent physical or operational errors before costly jobs launch, execution follows a two-tier governance scheme combining graph-level approval with tool-level parameter guardrails.  At the workflow tier, candidate plans undergo knowledge-grounded pre-execution review to separate scientific-logic risks from operational blockers, followed by deterministic graph validation of acyclicity, resource conflicts, concurrency bounds, and failure policies.  At the tool tier, configurable parameter guardrails pause sensitive numerical calls and expose their structured schemas for inspection or revision, turning implicit model choices into auditable scientific configurations.

Approved workflow nodes execute over a decoupled substrate of composable atomic tools paired with structured domain retrieval (Figure~\ref{fig:architecture}(a) and Table~\ref{tab:tool-coverage}).  The illustrated groups comprise code and database retrieval, ABACUS first-principles calculations and LAMMPS molecular dynamics, DeePMD and DeePTB surrogates, and DPNEGF transport.  Factoring numerical capabilities into strongly typed atomic operations separates workflow planning from solver-specific execution, allowing the same building blocks to be recombined across dataset generation, model training, electronic screening, and device transport.  Coupled procedures such as DPNEGF quantum transport are decomposed into eight recoverable workflow atoms, enabling localized diagnosis and step-level retry from supercell assembly and overlap conversion to transmission solving without discarding upstream results.  Tool configuration and physical analysis are grounded jointly by crystal-database interfaces, online literature search, and a local retrieval-augmented knowledge base\cite{lewis2020rag} that segments domain source code along Python abstract syntax tree (AST) boundaries alongside documentation, tutorials, and embedded papers to preserve callable schemas and theoretical references.

\begin{table*}[!tbp]
  \centering
  \small
  \caption{Composable scientific-tool and knowledge substrate of \pilot.}
  \label{tab:tool-coverage}
  \setlength{\tabcolsep}{7pt}
  \renewcommand{\arraystretch}{1.08}
  {\renewcommand{\tabularxcolumn}[1]{m{#1}}%
  \begin{tabularx}{\textwidth}{@{}>{\raggedright\arraybackslash}m{0.225\textwidth}>{\raggedright\arraybackslash}m{0.285\textwidth}X@{}}
    \toprule
    \multicolumn{1}{@{}c}{\textbf{Coverage area}} & \multicolumn{1}{c}{\textbf{Software and interfaces}} & \multicolumn{1}{c@{}}{\textbf{Atomic capabilities covered}} \\
    \midrule
    Domain knowledge and crystal databases & AST-aware ChromaDB RAG, web search, Materials Project, COD, C2DB & Retrieve code schemas, tutorials, and literature; query and download bulk and low-dimensional crystal structures \\
    \addlinespace[5.5pt]
    Structure and device construction & ASE, internal structure and supercell builders & Convert crystallographic formats; build chirality variants, strained cells, and stacked transport supercells \\
    \addlinespace[5.5pt]
    First-principles labeling & ABACUS, dftio & Run SCF and NSCF reference calculations; parse Hamiltonians, sparse overlaps, eigenvalues, and DFT band gaps \\
    \addlinespace[5.5pt]
    Surrogate-model development & DeePTB-SK, DeePTB-E3, DeePMD-kit, DPA-3 & Generate training configurations, stage self-contained datasets, and train or fine-tune electronic and interatomic models \\
    \addlinespace[5.5pt]
    Atomistic relaxation and sampling & DP-GEN, LAMMPS & Explore configuration space; run geometry relaxation, uniaxial strain loading, and boundary-constrained thermal dynamics \\
    \addlinespace[5.5pt]
    Electronic-structure analysis & DeePTB, Julia sparse eigensolver, diagnostic gap analyzers & Predict Hamiltonians, dense or large-scale local bands, and DOS/PDOS; extract reciprocal-space band-edge diagnostics \\
    \addlinespace[5.5pt]
    Quantum transport & Eight modular DPNEGF workflow atoms & Partition lead and channel regions, convert sparse overlaps, evaluate coherent transmission, and integrate conductance \\
    \addlinespace[5.5pt]
    Post-processing and visualization & Python regression, Matplotlib, structure and Brillouin-zone encoders & Fit scaling laws, generate publication figures, and encode 3D crystal structures and reciprocal-space paths \\
    \bottomrule
  \end{tabularx}}
  \par\vspace{4.5pt}
  \begin{minipage}{\textwidth}
    \footnotesize All listed capabilities have undergone functional acceptance testing across deployment modes, with test records detailed in Supporting Information Section~S12.
  \end{minipage}
\end{table*}

\subsection{Hybrid HPC execution harness and diagnostic metacognitive control}

Once workflow tasks are approved, an evidence-driven execution harness coordinates task submission, result collection, and workflow resumption across local workstations and remote HPC resources within isolated session workspaces (Figure~\ref{fig:architecture}(b,c)).  Independent tasks can be submitted in parallel within the declared dependencies and configurable concurrency limits.  Session-bound profiles retain lightweight retrieval, parsing, and plotting locally while dispatching compute-intensive DFT labeling, surrogate-model training, molecular dynamics, and transport tasks to Slurm clusters or Bohrium cloud infrastructures\cite{zhang2026bohrium}.  Across distributed transfers, recursive path staging packages nested file dependencies automatically while preventing filename collisions, and deterministic idempotency keys guard interrupted submissions against silent duplication.  For multi-hour remote batches, a local runner monitors job progress and collects outputs in the background.  Completed results are returned to the originating research session so that physical review and dependent calculations can resume.

Across local and remote runs, the harness preserves research continuity by recording intermediate and final products in a provenance-linked workspace state (Supporting Information Table~S6).  Generated structures, quantum matrices, model checkpoints, spectra, and logs remain bound to their originating task nodes and input configurations in accordance with scientific provenance principles\cite{moreau2013prov}.  Storing file-level artifacts alongside compact structured summaries allows large numerical arrays and trained models to pass directly between solvers without traversing the language-model context window, while preserving full lineage visibility for checkpoint reuse and multi-stage auditing.

Building on this persistent evidence state, scientific metacognitive control connects physical auditing to adaptive refinement in the four-stage loop of Figure~\ref{fig:architecture}(b): planning, dispatch, audit, and refinement.  The audit evaluates whether returned calculations physically resolve the target observable.  Analysis tools return observable-level structured diagnostics alongside raw outputs to expose silent numerical failures that terminate cleanly yet distort near-Fermi physics.  Band-structure and gap analyzers, for instance, report fractional reciprocal-space coordinates of the valence-band maximum and conduction-band minimum directly from the sampled wave-vector list, paired with validity and under-sampling risk indicators.  Figure~\ref{fig:architecture}(c) illustrates this decision with coarse sampling that misses band extrema and localized sampling that resolves the near-edge region.  The controller judges whether the available evidence is sufficient, uses retained artifacts to configure localized refinement or parameter updates when needed, and returns these tasks to the planning and execution loop.  Downstream trend regression is coupled with literature retrieval to compare empirical scaling forms with analytic theory.

\subsection{Multi-scale electronic-structure and quantum-transport methodology for CNTs}

Capturing CNT electronic structure and quantum transport across chirality, axial deformation, and finite temperature requires coupling first-principles reference calculations with dual machine-learning surrogates for atomic configurations and electronic Hamiltonians (Figure~\ref{fig:architecture}(d)).  The four stages illustrated in panel (d) connect CNT structures and reference matrices to dual surrogates, family-dependent band-gap analysis, and lead--channel--lead transport; the plotted trends serve as schematic guides to the calculations reported in the Results section.  Atomic-orbital DFT calculations in ABACUS\cite{chen2016abacus} provide a unified ab initio baseline across all modeling tiers, supplying total energies and atomic forces for interatomic-potential construction together with Kohn--Sham Hamiltonians, sparse overlap matrices, and reference dispersions for electronic-model development.  Concurrent active-learning exploration with DP-GEN\cite{zhang2020dpgen} parameterizes a DeePMD interatomic potential\cite{zhang2018deep} that governs structural relaxation, axial-strain equilibration, and finite-temperature molecular-dynamics sampling, while an equivariant DeePTB-E3 model\cite{gu2024deeptb} predicts tight-binding Hamiltonians within the same local orbital representation across arbitrary chiralities and supercell sizes.  On pristine, relaxed, and strained periodic tubes, near-Fermi band dispersions and band gaps are resolved by pairing dense or local sparse eigensolvers with diagnostic-guided reciprocal-space refinement, providing a consistent electronic foundation for family-resolved scaling regressions across chiral geometry and mechanical deformation.

Extending this electronic representation to two-terminal devices, periodic CNT unit cells are assembled into boundary-constrained transport supercells whose fixed terminal regions preserve structural matching with semi-infinite electrodes during geometry optimization and canonical molecular-dynamics sampling.  For each sampled atomic configuration $i$, predicted DeePTB-E3 Hamiltonians and converted first-principles sparse overlap matrices enter coherent DPNEGF calculations\cite{zou2025dpnegf} employing the Sancho--Rubio surface Green's function method to evaluate the energy-resolved transmission spectrum $\mathcal{T}_i(E)$ within the Landauer formalism\cite{brandbyge2002method}.  The zero-bias conductance of configuration $i$ at temperature $T$ and chemical potential $\mu$ is obtained by integrating $\mathcal{T}_i(E)$ against the thermal broadening kernel of the Fermi--Dirac distribution $f(E,\mu,T)$ according to
\begin{equation}
  \begin{aligned}
    G_i(T) &= G_0 \int \mathcal{T}_i(E)\left[-\frac{\partial f(E,\mu,T)}{\partial E}\right]\mathrm{d}E, \\
    G_0 &= \frac{2e^2}{h},
  \end{aligned}
  \label{eq:landauer}
\end{equation}
and the observable conductance under finite temperature or applied strain is evaluated as the configurational average over $N$ equilibrated trajectory frames via
\begin{equation}
  \overline{G}(T) = \frac{1}{N}\sum_{i=1}^{N} G_i(T).
  \label{eq:ensemble-conductance}
\end{equation}
Performing Fermi--Dirac integration on each individual snapshot prior to ensemble averaging defines a quasi-static coherent-transport formulation that captures elastic backscattering from thermal lattice distortions alongside thermal carrier activation across finite band gaps, with complete dataset constructions, basis settings, and numerical protocols provided in Supporting Information Sections~S1--S10.

\section{Results}\label{sec:cnt}
\subsection{Self-iterating agent execution and diagnostic workflow verification}
\label{subsec:agent-functional-tests}
\label{subsec:agent-cases}

\begin{figure*}[!tbp]
  \centering
  \includegraphics[width=0.94\textwidth,height=0.48\textheight,keepaspectratio]{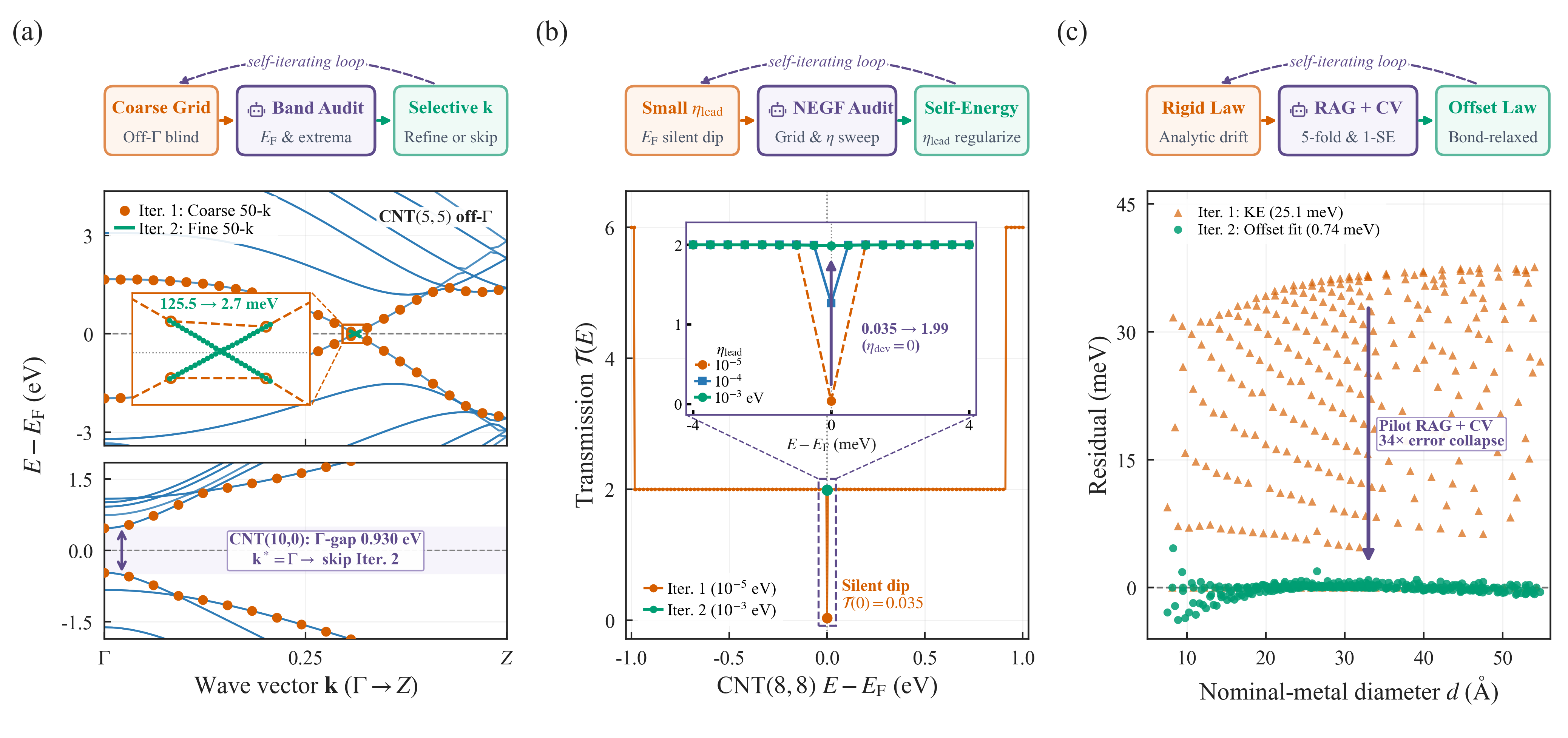}
  \caption{Observable-driven closed-loop self-iteration against silent physical and numerical failures in \pilot.  (a) Selective reciprocal-space sampling loop along $\Gamma\rightarrow Z$, showing 260-orbital $\mathrm{CNT}(5,5)$ dispersions at top where reciprocal-space band-edge diagnostics detect an interior crossing near $k_z^*\approx 0.311$ and trigger local 50-point refinement that reduces the apparent gap from $125.5$ to $2.7\,\mathrm{meV}$ in the inset, contrasted at bottom with the 520-orbital $\mathrm{CNT}(10,0)$ dispersions.  A local check confirms the $0.930\,\mathrm{eV}$ direct gap at $\Gamma$, supporting the decision to skip routine refinement for $\Gamma$-edge tubes.  (b) Quantum-transport self-energy diagnostic loop on a pristine 768-atom $\mathrm{CNT}(8,8)$ supercell with a 501-point baseline energy grid, where an electrode broadening of $\eta_{\mathrm{lead}}=10^{-5}\,\mathrm{eV}$ produces a silent single-node collapse to $\mathcal{T}(0)=0.035$ across the $\mathcal{T}=2$ metallic plateau, and two 17-point GPU scans at $\eta_{\mathrm{device}}=0$ in the $\pm 4\,\mathrm{meV}$ inset restore $\mathcal{T}(0)$ through $1.266$ at $10^{-4}\,\mathrm{eV}$ to $1.99$ at $10^{-3}\,\mathrm{eV}$.  (c) Theory-benchmarking and scaling-selection loop across 307 relaxed nominal-metal CNTs, showing a 34-fold reduction in root-mean-square error (RMSE) from $25.1\,\mathrm{meV}$ for the ideal-rolling Kleiner--Eggert prediction to a fitting RMSE of $0.74\,\mathrm{meV}$ for the relaxation-offset law.}
  \label{fig:agent-iteration}
\end{figure*}

We first evaluate \pilot itself across full-stack functional acceptance tests, forward workflow synthesis, and representative closed-loop diagnostic tasks spanning electronic-structure and quantum-transport simulations (Figure~\ref{fig:agent-iteration}).  Functional verification across the service-backed and serverless Codex plugin deployments confirms end-to-end operability over all eight capability categories in Table~\ref{tab:tool-coverage}, covering retrieval-augmented knowledge queries, crystal-database access, structure generation, ABACUS reference labeling, DeePTB and DeePMD model preparation, LAMMPS sampling, reciprocal-space band analysis, modular DPNEGF transport, and quantitative visualization (Supporting Information Video~S1 and Sections~S11 and S12).  Beyond individual tool calls, presenting raw $\mathrm{CNT}(5,5)$ coordinates alongside a high-level electronic-model objective verifies intent-driven workflow synthesis without step-by-step procedural prompts.  \pilot infers the intermediate steps and, after plan approval, converges $2\mathrm{s}2\mathrm{p}1\mathrm{d}$ ABACUS self-consistent labeling to $|\Delta\rho|<10^{-8}$, parses $260\times 260$ real-space $H(\mathbf{R})$ and $S(\mathbf{R})$ blocks via dftio, resolves training-schema assertions while reusing persisted DFT matrices without recomputation, and completes 300 epochs of DeePTB-E3 training with a best training loss of $0.0152$.  \pilot verifies that the resulting checkpoint loads for downstream inference.

Moving from forward synthesis to observable-driven metacognitive feedback, the first closed-loop case targets silent under-sampling along the one-dimensional $\Gamma\rightarrow Z$ nanotube path.  In a three-tube validation test, \pilot compares a uniform 50-point scan with a local 50-point scan around the sampled band edges of each tube.  When the band crossing lies between grid points, the coarse scan can converge while overestimating the gap.  Auditing valence-count Fermi levels and fractional band-edge payloads rather than solver exit codes, \pilot detects interior extrema on $\mathrm{CNT}(5,5)$ near $k_z^*\approx 0.311$ and dispatches a localized 50-point scan over $k_z\in[0.306,0.317]$ that collapses the apparent gap by $46$-fold from $125.5$ to $2.7\,\mathrm{meV}$ in the upper panel of Figure~\ref{fig:agent-iteration}(a), with a parallel refinement on $\mathrm{CNT}(6,6)$ reducing $55.6$ to $4.7\,\mathrm{meV}$.  Conversely, on semiconducting $\mathrm{CNT}(10,0)$ in the lower panel of Figure~\ref{fig:agent-iteration}(a), the coarse scan places both band edges at $\Gamma$.  The local check changes the $0.930\,\mathrm{eV}$ direct gap by less than $7\,\mu\mathrm{eV}$.  In the chirality-wide survey, \pilot skips routine local refinement for $\Gamma$-edge tubes and generates individualized fine-grid windows for more than 200 chiralities with off-$\Gamma$ extrema.

Extending physical governance to device-level coherent quantum transport, \pilot coordinates eight modular DPNEGF workflow atoms across supercell construction, terminal-constrained LAMMPS relaxation, and surface Green's function evaluation in Figure~\ref{fig:agent-iteration}(b).  Before transport submission, \pilot detects that the $4.26\,\text{\AA}$ principal layers of the $(9,0)$ and $(10,0)$ zigzag tubes fall short of the $8.47\,\text{\AA}$ DeePTB-E3 cutoff.  It expands the layers to $12.78\,\text{\AA}$ and repeats the relaxation with the terminal atoms fixed.  At the Green's function solver tier, evaluating a 501-point zero-bias spectrum on a pristine 768-atom $\mathrm{CNT}(8,8)$ supercell with $9.84\,\text{\AA}$ principal layers across CPU and GPU backends reveals an isolated dip in the metallic transmission plateau.  Under a small electrode imaginary broadening of $\eta_{\mathrm{lead}}=10^{-5}\,\mathrm{eV}$ with $\eta_{\mathrm{device}}=0$, the CPU and CUDA solvers terminate cleanly but both yield $\mathcal{T}(0)\approx0.035$, flanked by $\mathcal{T}=2$ at $\pm4\,\mathrm{meV}$.  \pilot flags this single-point drop alongside the unconverged Fermi-level log rather than misinterpreting it as a gap, and runs interactive GPU sweeps to isolate its numerical origin (Supporting Information Section~S12).  The dip persists under $1\,\mathrm{meV}$ energy spacing or $\eta_{\mathrm{device}}=10^{-3}\,\mathrm{eV}$, whereas raising $\eta_{\mathrm{lead}}$ from $10^{-5}$ through $10^{-4}$ to $10^{-3}\,\mathrm{eV}$ at $\eta_{\mathrm{device}}=0$ restores $\mathcal{T}(0)$ through $1.266$ to $1.99$ in the inset of Figure~\ref{fig:agent-iteration}(b).

Closing the loop from numerical diagnostics to physical interpretation, \pilot couples series-clustered scaling regression with literature retrieval across 307 relaxed nominal-metal CNTs in Figure~\ref{fig:agent-iteration}(c).  Benchmarking computed gaps against the retrieved analytic Kleiner--Eggert curvature relation for rigidly rolled graphene reveals systematic positive residuals reaching $38\,\mathrm{meV}$ with an overall RMSE of $25.1\,\mathrm{meV}$.  Using five-fold cross-validation with complete $2n+m$ series held out and the one-standard-error rule, \pilot selects a three-parameter finite-range offset law.  The fitting RMSE falls 34-fold to $0.739\,\mathrm{meV}$, and the RMSE on held-out series is $0.787\,\mathrm{meV}$.  The systematic departure from ideal-rolling theory motivates the paired investigation of structural relaxation below.

\subsection{Dual-surrogate construction and cross-scale fidelity verification}

Preventing silent error cascades across geometry relaxation, thermal sampling, band-gap screening, and device transport requires grounding the structural and electronic surrogates on a consistent first-principles baseline and gating downstream workflows on multi-level accuracy checks.  Within one provenance-tracked substrate, \pilot unifies reference ABACUS labeling, dataset extraction, training-configuration synthesis, and diagnostic benchmarking for the DeePMD interatomic potential and the DeePTB-E3 electronic Hamiltonian, eliminating manual format and basis mismatches across codes.  At the structural tier, the resulting DeePMD potential achieves a per-atom energy RMSE of $0.663\,\mathrm{meV\,atom^{-1}}$ and a Cartesian force RMSE of $0.0511\,\mathrm{eV\,\text{\AA}^{-1}}$ across 2200 configurations spanning CNT chiralities and temperatures (Figure~\ref{fig:model-validation}(a,b)).

\begingroup
\setlength{\intextsep}{9bp}
\begin{figure*}[!tbp]
  \centering
  \includegraphics[width=0.84\textwidth,height=0.50\textheight,keepaspectratio]{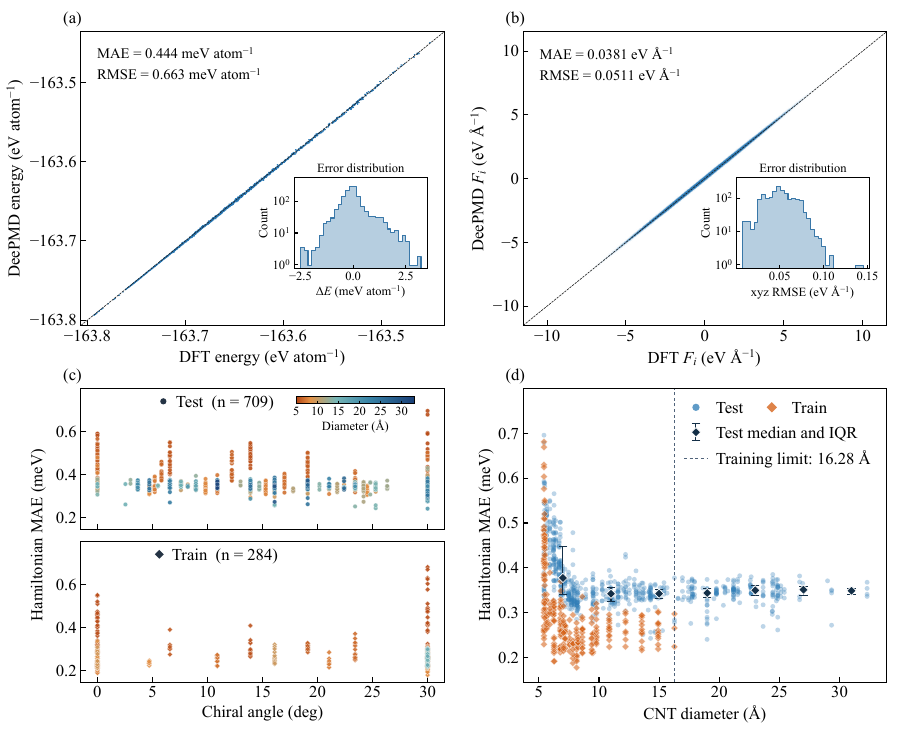}
  \caption{Dual-surrogate accuracy and transferability across CNT configurations.  DeePMD versus ABACUS per-atom energies (a) and Cartesian forces (b) for 2200 configurations.  Insets show signed energy errors and per-configuration force RMSEs.  (c) DeePTB-E3 Hamiltonian mean absolute error (MAE) versus chiral angle, colored by diameter for 709 test and 284 training configurations.  (d) MAE versus diameter.  Dark diamonds and bars show test medians and interquartile ranges (IQR) in $4\,\text{\AA}$ bins starting at $5\,\text{\AA}$.  The dashed line marks the training limit of $16.28\,\text{\AA}$.}
  \label{fig:model-validation}
\end{figure*}
\endgroup

Active-learning exploration from 50 to 900 K and independent tests under $\pm 4\%$ axial strain place over $99\%$ of visited configurations in the low-force-deviation regime below $0.08\,\mathrm{eV\,\text{\AA}^{-1}}$, while predicted phonon dispersions reproduce ABACUS and phonopy branches for the training-represented $(6,6)$ tube as well as the unseen $(6,0)$ chirality (Supporting Information Sections~S2--S4 and Figure~S1).

At the electronic-matrix tier, automated Hamiltonian benchmarking within the tool substrate evaluates DeePTB-E3 across chiral angle and tube diameter before high-throughput screening launches (Figure~\ref{fig:model-validation}(c,d)).  Across 284 training configurations, the matrix-element MAE averages $0.294\,\mathrm{meV}$, with a median of $0.266\,\mathrm{meV}$.  The corresponding mean and median for 709 disjoint evaluation configurations are $0.368$ and $0.351\,\mathrm{meV}$, respectively (Supporting Information Table~S1).  The training set spans 23 chiralities and 10 chiral angles, with diameters ranging from $5.43$ to $16.28\,\text{\AA}$.  The evaluation set extends this coverage to 101 chiralities, 34 chiral angles, and diameters up to $32.30\,\text{\AA}$.

Despite the strong dependence of CNT electronic structure on chirality, the Hamiltonian prediction errors show no clear monotonic trend with chiral angle (Figure~\ref{fig:model-validation}(c)).  The largest errors occur at several distinct chiral angles but are concentrated in the smallest-diameter tubes.  With increasing diameter, the error distribution narrows and the median test MAE stabilizes near $0.35\,\mathrm{meV}$, even beyond the maximum training diameter (Figure~\ref{fig:model-validation}(d)).  This trend is consistent with diminishing curvature-induced distortions of local bonding as the nanotube wall approaches the planar graphene limit.

To test whether this transferability extends to near-Fermi observables, \pilot compares DeePTB-E3 band gaps and dispersions directly with first-principles calculations.  Across 24 pre-relaxation zigzag CNTs evaluated on identical coordinates, predicted DeePTB-E3 band gaps match direct ABACUS results with an RMSE of $1.108\,\mathrm{meV}$ and an MAE of $0.771\,\mathrm{meV}$ (Supporting Information Figure~S2).  Extending this observable check to the chiral $(56,32)$ nanotube with a nominal diameter of $60.40\,\text{\AA}$, equivalent to $6.04\,\mathrm{nm}$, 50 local DeePTB-E3 bands near the Fermi level closely track direct ABACUS dispersions along $\Gamma\rightarrow Z$ and around the interior off-$\Gamma$ near-crossing after rigid energy alignment (Supporting Information Section~S5 and Figure~S3).  These comparisons establish millielectronvolt-scale accuracy for the zigzag band gaps and demonstrate the transferability of near-Fermi band predictions to a $6.04\,\mathrm{nm}$ tube.

\subsection{Diagnostic-refined chirality-wide band-gap atlas, relaxation reversal, and strain evolution}
\label{subsec:relaxation}
\label{subsec:strain-gaps}

\begin{figure*}[!tbp]
  \centering
  \includegraphics[width=0.84\textwidth,height=0.50\textheight,keepaspectratio]{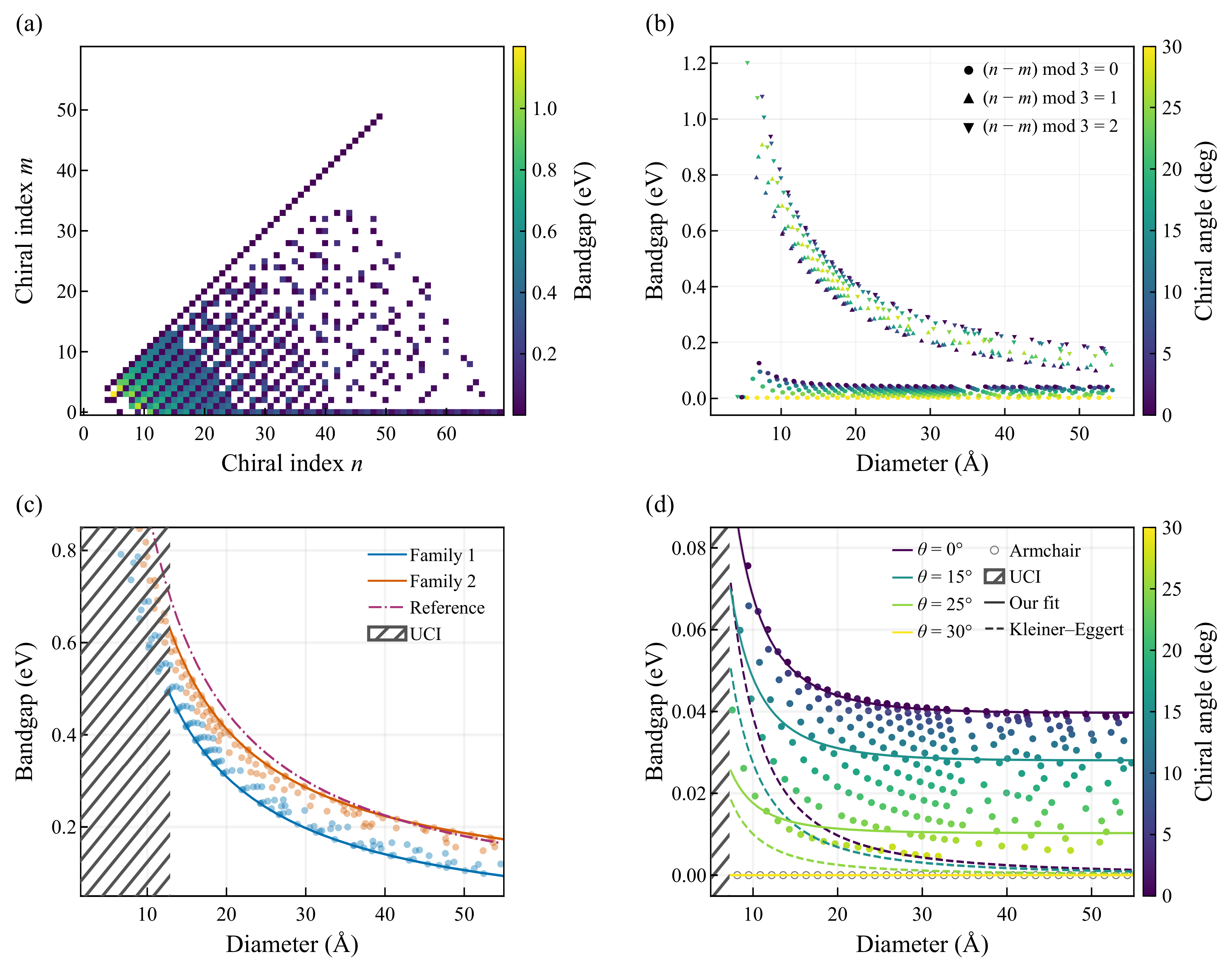}
  \caption{Diagnostic-refined chirality-wide CNT band-gap atlas and quantitative scaling regressions.  (a) Computed band gaps across 569 relaxed structures mapped over unique chiral indices $(n,m)$ with $n\ge m$.  (b) Diameter projection of the 560 structures satisfying $d\le 55\,\text{\AA}$, where marker shapes distinguish nominal families $(n-m)\bmod 3$ and color encodes standard chiral angle $\theta$.  (c) Four-parameter semiconducting fit over 202 tubes above $12.85\,\text{\AA}$ among 246 displayed observations, showing $\theta=0^\circ$ family envelopes alongside the empirical $0.9/d_{\rm nm}$ reference.  (d) Three-parameter nominal-metal fit over 307 tubes above $7.36\,\text{\AA}$ among 314 displayed observations, comparing representative chiral-angle curves against the ideal-rolling Kleiner--Eggert curvature relation, with armchair tubes marked by open circles at zero gap.  Hatched regions labeled UCI in (c,d) indicate small-diameter curvature-dominated observations below the fitted lower thresholds that are excluded from regression, with residual diagnostics detailed in Supporting Information Figure~S4 and Section~S6.}
  \label{fig:gap-atlas}
  \label{fig:gap-fits}
\end{figure*}

Deploying the validated DeePMD and DeePTB-E3 surrogates within \pilot's diagnostic reciprocal-space workflow yields a chirality-resolved band-gap atlas across 569 uniquely indexed CNTs satisfying $n\ge m$ (Figure~\ref{fig:gap-atlas}(a)).  By combining exhaustive coverage of all unique chiralities with $n,m\le 20$ and an extended selection reaching chiral indices below 70 for periodic cells under 2500 atoms, the scan spans 246 nominally semiconducting tubes with $(n-m)\bmod 3 = 1$ or $2$ and 323 nominally metallic tubes with $(n-m)\bmod 3 = 0$.  The survey uses a 51-point axial grid for the initial scan, with tenfold denser sampling for armchair tubes.  Automated band-edge diagnostics audit these scans and trigger individualized local k-mesh refinement for the more than 200 chiralities whose band extrema lie away from $\Gamma$, merging coarse and fine eigenvalue spectra without interpolation so narrow curvature gaps and large-cell dispersions are free from coarse-grid inflation.  Projected against tube diameter for the 560 structures with $d\le 55\,\text{\AA}$ in Figure~\ref{fig:gap-atlas}(b), the refined semiconducting gaps separate cleanly into two angularly modulated branches around an inverse-diameter envelope, whereas nominally metallic chiralities populate a millielectronvolt-scale secondary-gap regime below $0.1\,\mathrm{eV}$.

Following the regression and literature-benchmarking workflow established in Figure~\ref{fig:agent-iteration}(c), Figure~\ref{fig:gap-fits}(c,d) develops these family patterns into quantitative finite-range scaling laws tested against analytic theory.  Above the Bayesian-information-criterion lower threshold of $12.85\,\text{\AA}$, 202 semiconducting tubes spanning $12.89$--\allowbreak$54.60\,\text{\AA}$ follow the four-parameter relation
\begin{equation}
  E_g(d,\theta,s) = \frac{A}{d} + b_0 + s\cos(3\theta)\left(B_0 + \frac{B_2}{d^2}\right),
  \label{eq:semiconductor-fit}
\end{equation}
where $s=-1$ for family 1 and $s=+1$ for family 2, with fitted coefficients $A=7.141\,\mathrm{eV\,\text{\AA}}$, $b_0=3.59\,\mathrm{meV}$, $B_0=38.05\,\mathrm{meV}$, and $B_2=5.52\,\mathrm{eV\,\text{\AA}^2}$ (Figure~\ref{fig:gap-fits}(c) and Supporting Information Table~S2).  Five-fold cross-validation holding out complete $2n+m$ series yields an RMSE of $1.137\,\mathrm{meV}$ alongside a $1.00\,\mathrm{meV}$ fitting RMSE, reducing residual errors by nearly two orders of magnitude relative to the $89.02\,\mathrm{meV}$ RMSE of the conventional diameter-only baseline $E_g = 0.9/d_{\mathrm{nm}}$\cite{saito1998physical} (Supporting Information Figure~S4(a) and Section~S8).  Physically, the leading $A/d$ term reflects circumferential wave-vector quantization of the graphene Dirac cone, while the signed $s\cos(3\theta)$ factor captures opposite directional displacements of the family-1 and family-2 quantization lines under curvature, trigonal warping, and bond anisotropy\cite{saito1998physical,kane1997size}, producing a branch splitting $2\cos(3\theta)(B_0+B_2/d^2)$ that vanishes toward the armchair limit.  Within the sampled window $12.89\le d\le 54.60\,\text{\AA}$, the diameter-independent terms $b_0$ and $B_0$ absorb finite-range polynomial truncation, relaxation-induced bond anisotropy, and basis or k-grid discretization, defining Eq.~\eqref{eq:semiconductor-fit} as an accurate finite-domain interpolation rather than an asymptotic infinite-diameter law.

For the $(n-m)\bmod 3 = 0$ family, literature-grounded benchmarking compares the refined DeePTB-E3 gaps against the analytic curvature relation derived by Kleiner and Eggert for rigidly rolled graphene\cite{kleiner2001bandgaps}, which at zero strain and twist with diameter $d$ and standard chiral angle $\theta$ from $0^\circ$ at zigzag to $30^\circ$ at armchair reads
\begin{equation}
  E_g^{\mathrm{KE}}(d,\theta) = \frac{\gamma a^2}{4d^2}|\cos(3\theta)|,
  \label{eq:metallic-curvature}
\end{equation}
with literature parameters $\gamma=2.5\,\mathrm{eV}$ and $a=2.49\,\text{\AA}$ giving $\gamma a^2/4 = 3.8750625\,\mathrm{eV\,\text{\AA}^2}$.  Evaluating ten candidate functional forms across 307 nominal-metal tubes spanning $7.55$--$54.73\,\text{\AA}$ above the $7.36\,\text{\AA}$ threshold, with symmetry-protected armchair gaps recorded as zero (Supporting Information Section~S9), complete-$2n+m$-series five-fold parsimony selection identifies the finite-range interpolation
\begin{equation}
  E_g^{\mathrm{fit}}(d,\theta) = \left(c_0 + \frac{c_1}{d} + \frac{c_2}{d^2}\right)|\cos(3\theta)|,
  \label{eq:metallic-fit}
\end{equation}
with $c_0=41.26\,\mathrm{meV}$, $c_1=-0.163\,\mathrm{eV\,\text{\AA}}$, and $c_2=4.31\,\mathrm{eV\,\text{\AA}^2}$, achieving fitting, five-fold series-held-out, and nested-selection RMSEs of $0.739$, $0.787$, and $0.787\,\mathrm{meV}$ (Figure~\ref{fig:gap-fits}(d), Supporting Information Figure~S4(b) and Tables~S2 and S3).  By contrast, Eq.~\eqref{eq:metallic-curvature} incurs a $25.13\,\mathrm{meV}$ RMSE over the same 307 tubes and systematically underpredicts gaps at intermediate and large diameters, where $c_0\approx 41.3\,\mathrm{meV}$ mirrors the $B_0\approx 38.1\,\mathrm{meV}$ scale in Eq.~\eqref{eq:semiconductor-fit}.  Beyond finite-window truncation and discretization within $7.55\le d\le 54.73\,\text{\AA}$, this theory--simulation discrepancy directly reflects the absence of atomic relaxation in the ideal-rolling model, motivating a paired structural comparison within the retained workspace artifacts.

\begingroup
\setlength{\intextsep}{13bp}
\begin{figure*}[!tbp]
  \centering
  \includegraphics[width=0.84\textwidth,height=0.50\textheight,keepaspectratio]{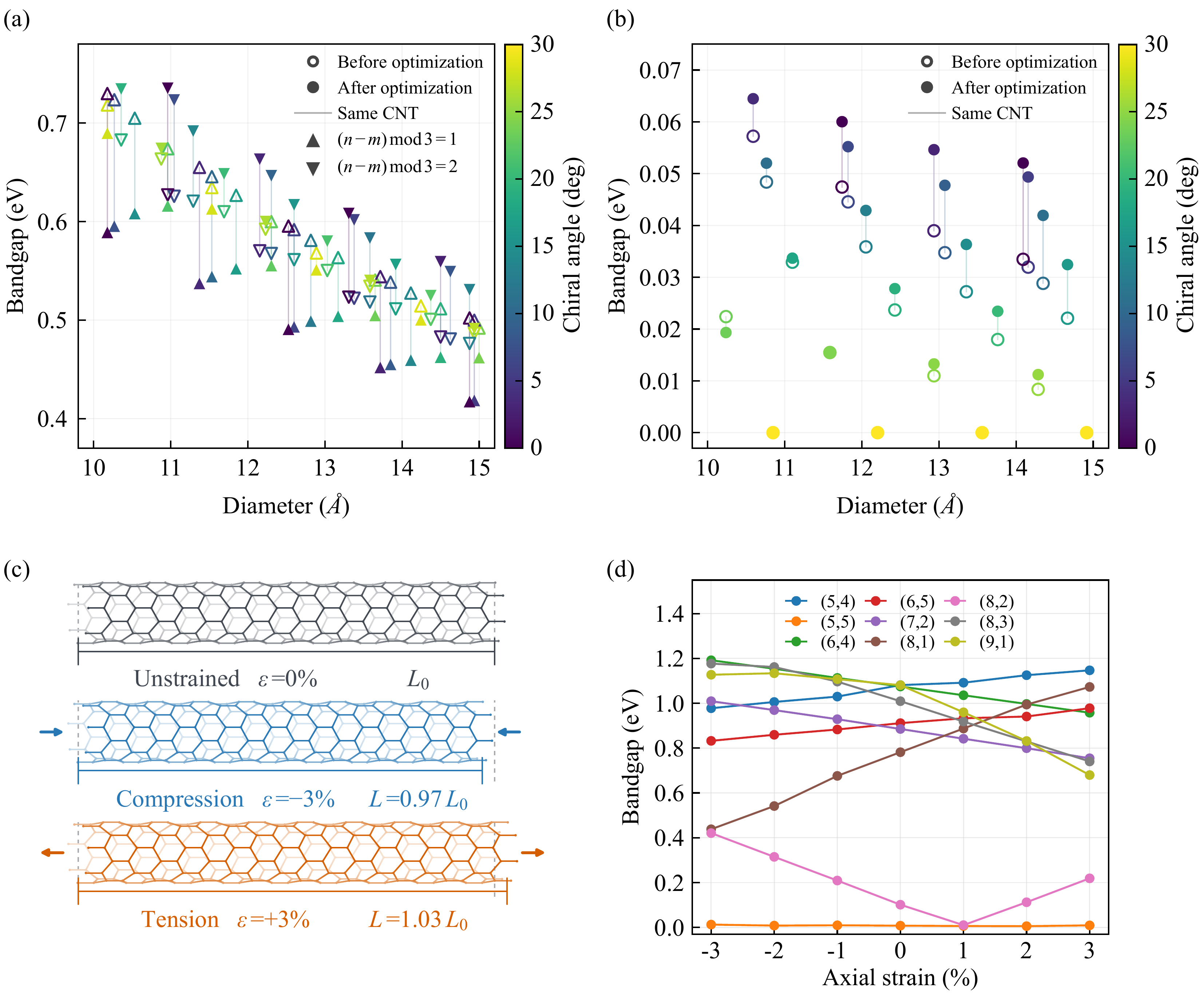}
  \caption{Internal relaxation-induced family reversal and uniaxial-strain band-gap evolution in CNTs.  (a) Paired band gaps before and after structural optimization for 45 semiconducting CNTs with nominal diameters of $10$--$15\,\text{\AA}$, with upward and downward triangles denoting $(n-m)\bmod 3 = 1$ and $2$.  (b) Corresponding paired band gaps for 23 nominally metallic CNTs across $10$--$15\,\text{\AA}$, where open and filled symbols connect ideal rolled and DeePMD-relaxed geometries and color indicates chiral angle $\theta$.  (c) Schematic of an unstrained CNT of axial period $L_0$ alongside configurations compressed at $\varepsilon=-3\%$ with $L=0.97L_0$ and elongated at $\varepsilon=+3\%$ with $L=1.03L_0$.  (d) Relaxed DeePTB-E3 band-gap trajectories across seven axial-strain states from $-3\%$ to $+3\%$ for nine representative chiralities relaxed via DeePMD energy minimization (Supporting Information Section~S6).}
  \label{fig:relaxation}
  \label{fig:strain}
\end{figure*}
\endgroup

Comparing ideal rolled coordinates against DeePMD-relaxed geometries across 68 matched CNTs with diameters of $10$--$15\,\text{\AA}$ confirms that structural optimization qualitatively reshapes the low-energy gap hierarchy (Figure~\ref{fig:relaxation}(a,b)).  Across the 45 semiconducting pairs in Figure~\ref{fig:relaxation}(a), atomic relaxation reverses the ideal-rolling family ordering by reducing family-1 gaps while enlarging family-2 gaps, with shift magnitudes peaking toward the zigzag direction $\theta=0^\circ$ and vanishing toward $\theta=30^\circ$, accompanied by systematic geometry-dependent shifts across the 23 nominal metals in Figure~\ref{fig:relaxation}(b).  In a tight-binding Dirac-cone description, ideal rolling perturbs $\pi$--$\sigma$ hybridization and hopping solely through cylindrical curvature, whereas energy minimization relieves circumferential hoop stress and introduces inequivalent axial versus circumferential C--C bond lengths and bond angles.  This relaxation-induced bond anisotropy acts as an effective built-in uniaxial strain that displaces the circumferential Fermi wave vector by $\delta k_\perp \propto \cos(3\theta)$ opposite to the leading ideal-curvature shift\cite{kane1997size,yang1999strain}.  Acting on semiconducting quantization lines situated on opposite sides of the $K$ point, this common wave-vector shift moves family-1 states closer to the Dirac apex while pushing family-2 states farther away, explaining the family-ordering reversal alongside the persistent offset relative to ideal-rolling curvature theory.

Extending this deformation mechanism from internal relaxation to external mechanical loading, \pilot chains axial cell straining, LAMMPS energy minimization with the DeePMD potential, and diagnostic-refined DeePTB-E3 band evaluation across nine representative CNTs from $-3\%$ compression to $+3\%$ tension, totaling 63 relaxed electronic predictions with axial strain $\varepsilon=(L-L_0)/L_0$ (Figure~\ref{fig:strain}(c,d)).  The resulting trajectories in Figure~\ref{fig:strain}(d) follow the tight-binding Dirac-cone shift rule $\mathrm{d}E_g/\mathrm{d}\varepsilon \propto \mathrm{sgn}(2p+1)\cos(3\theta)$\cite{yang1999strain,minot2003strain}, where $p=0$ corresponds to family 1 and $p=-1$ to family 2.  Across the family-1 semiconductors $(5,4)$, $(6,5)$, and $(8,1)$, band gaps widen monotonically from compression to tension, exhibiting the steepest positive slope in near-zigzag $(8,1)$ where $\cos(3\theta)$ is largest.  Conversely, the family-2 semiconductors $(6,4)$, $(7,2)$, $(8,3)$, and $(9,1)$ narrow under tensile elongation, with near-zigzag $(9,1)$ displaying the sharpest tensile decline after passing a weak compressive maximum near $\varepsilon=-2\%$.  Most strikingly, in the chiral nominal metal $(8,2)$, tensile elongation drives the Dirac cone across its circumferential quantization line to cancel the zero-strain curvature and relaxation gap of approximately $0.10\,\mathrm{eV}$, producing V-shaped gap closing near $\varepsilon=+1\%$ followed by linear reopening, whereas the armchair $(5,5)$ tube remains symmetry-protected near zero gap throughout, directly foreshadowing the family-signed piezoresistive transport responses at finite temperature.

\subsection{High-throughput coherent quantum transport across chirality, thermal disorder, and finite strain}
\label{subsec:gauge-factor}

\begingroup
\setlength{\intextsep}{10bp}
To connect the chirality-resolved electronic landscape to device-level charge transport, \pilot chains its eight modular DPNEGF workflow atoms across device-supercell stacking, terminal-constrained structural relaxation, first-principles sparse-overlap conversion, and surface Green's function solving without manual matrix partitioning.  Across 102 CNT device supercells comprising six converged principal layers of at least $1.2\,\mathrm{nm}$ each, Figure~\ref{fig:conductance-scan} surveys low-temperature zero-bias conductance at $5\,\mathrm{K}$ using the zero-energy transmission approximation $g=G/G_0\simeq \mathcal{T}(0)$ of Eqs.~\eqref{eq:landauer} and \eqref{eq:ensemble-conductance}.

\begin{figure*}[!tbp]
  \centering
  \includegraphics[width=0.84\textwidth,height=0.48\textheight,keepaspectratio]{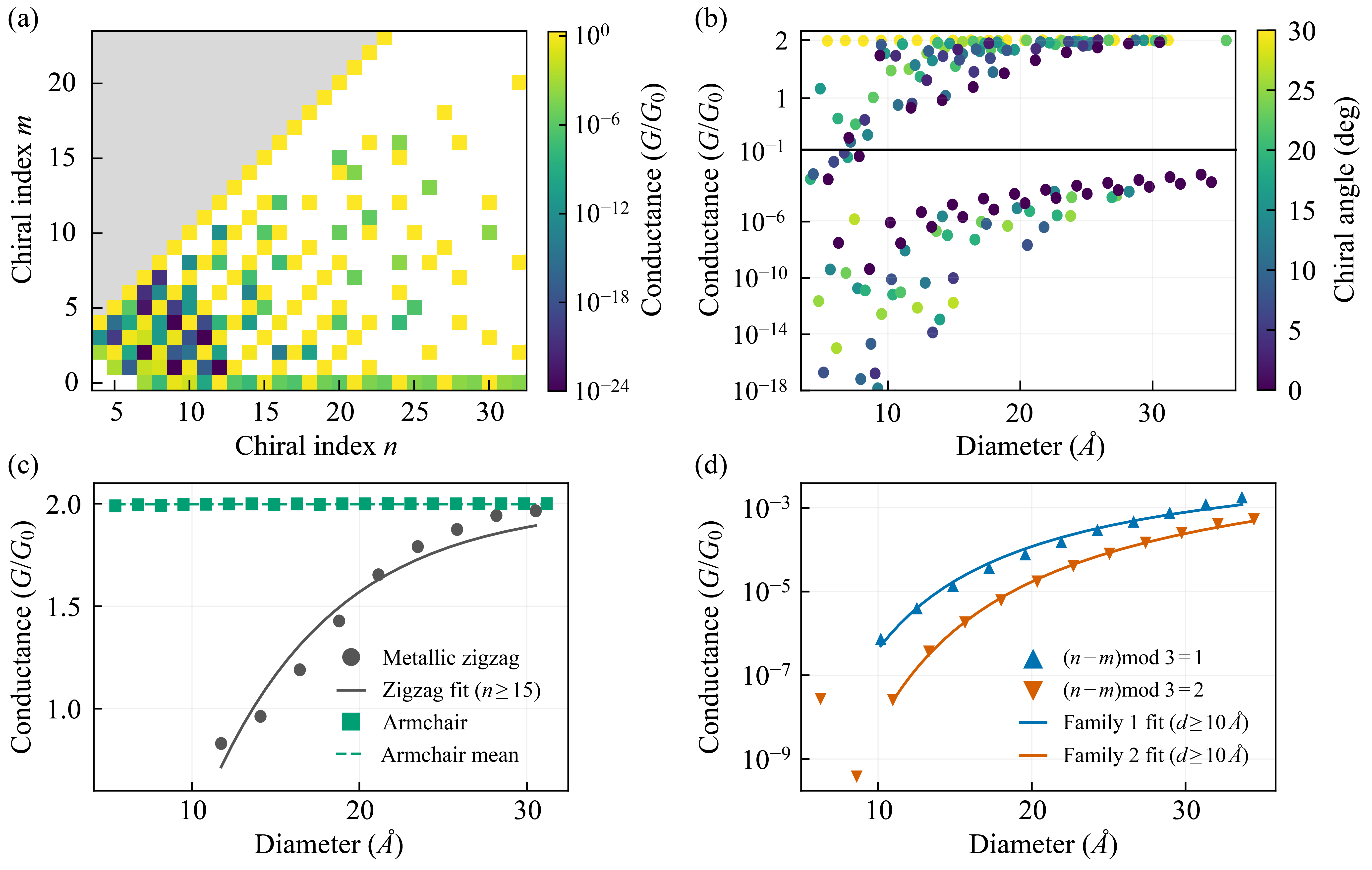}
  \caption{Low-temperature coherent conductance atlas and diameter scaling across 102 six-principal-layer CNT devices evaluated as $g=G/G_0\simeq \mathcal{T}(0)$ on $5\,\mathrm{K}$ structures.  (a) Chirality-index conductance map on a logarithmic color scale.  (b) Diameter projection colored by chiral angle, combining linear scaling above $g=0.1$ with logarithmic scaling below.  (c) Nominally metallic zigzag tubes with exponential asymptotic fit for $n\ge 15$ alongside the armchair plateau mean.  (d) Semiconducting zigzag families $(n-m)\bmod 3 = 1$ and $2$ with exponential tunneling fits for $d\ge 10\,\text{\AA}$ (Supporting Information Section~S10).}
  \label{fig:conductance-scan}
\end{figure*}

In Figure~\ref{fig:conductance-scan}(c), armchair tubes cluster tightly around a mean of $1.998\,G_0$, reflecting two symmetry-protected metallic channels crossing the Fermi level, whereas nominally metallic zigzag tubes rise toward this $2G_0$ plateau according to $g_{\mathrm{zz},0}(d)=2-C\exp[-k(d-d_0)]$ as increasing diameter suppresses their curvature- and relaxation-induced secondary gaps.

Conversely, gapped semiconducting zigzag families $r=1$ and $2$ in Figure~\ref{fig:conductance-scan}(d) span orders-of-magnitude lower conductances governed by coherent evanescent-wave tunneling across the finite six-layer scattering region.  Consistent with a one-dimensional Dirac midgap imaginary wave vector scaling as $\kappa\propto E_g\propto 1/d$, their conductances follow $g_r(d)=A_r\exp(-B_r/d)$, where the device-length-specific decay constants $B_1=113.4\,\text{\AA}$ and $B_2=159.2\,\text{\AA}$ satisfy $B_2>B_1$ in direct accord with the larger relaxed band gaps of family 2 established in Figure~\ref{fig:relaxation}(a).

Introducing finite-temperature lattice dynamics at scale, the hybrid execution harness orchestrates boundary-constrained LAMMPS NVT sampling, common-Fermi-reference DPNEGF transmission evaluation, and per-snapshot Fermi--Dirac integration across 272 chirality--temperature groups totaling 5422 thermal configurations from $50$ to $800\,\mathrm{K}$ (Figure~\ref{fig:temperature}(a,b)).  These ensemble trajectories reveal two opposing temperature trends governed by the competition between thermal-disorder backscattering and electronic Fermi broadening.

\begin{figure*}[!tbp]
  \centering
  \includegraphics[width=0.92\textwidth,height=0.50\textheight,keepaspectratio]{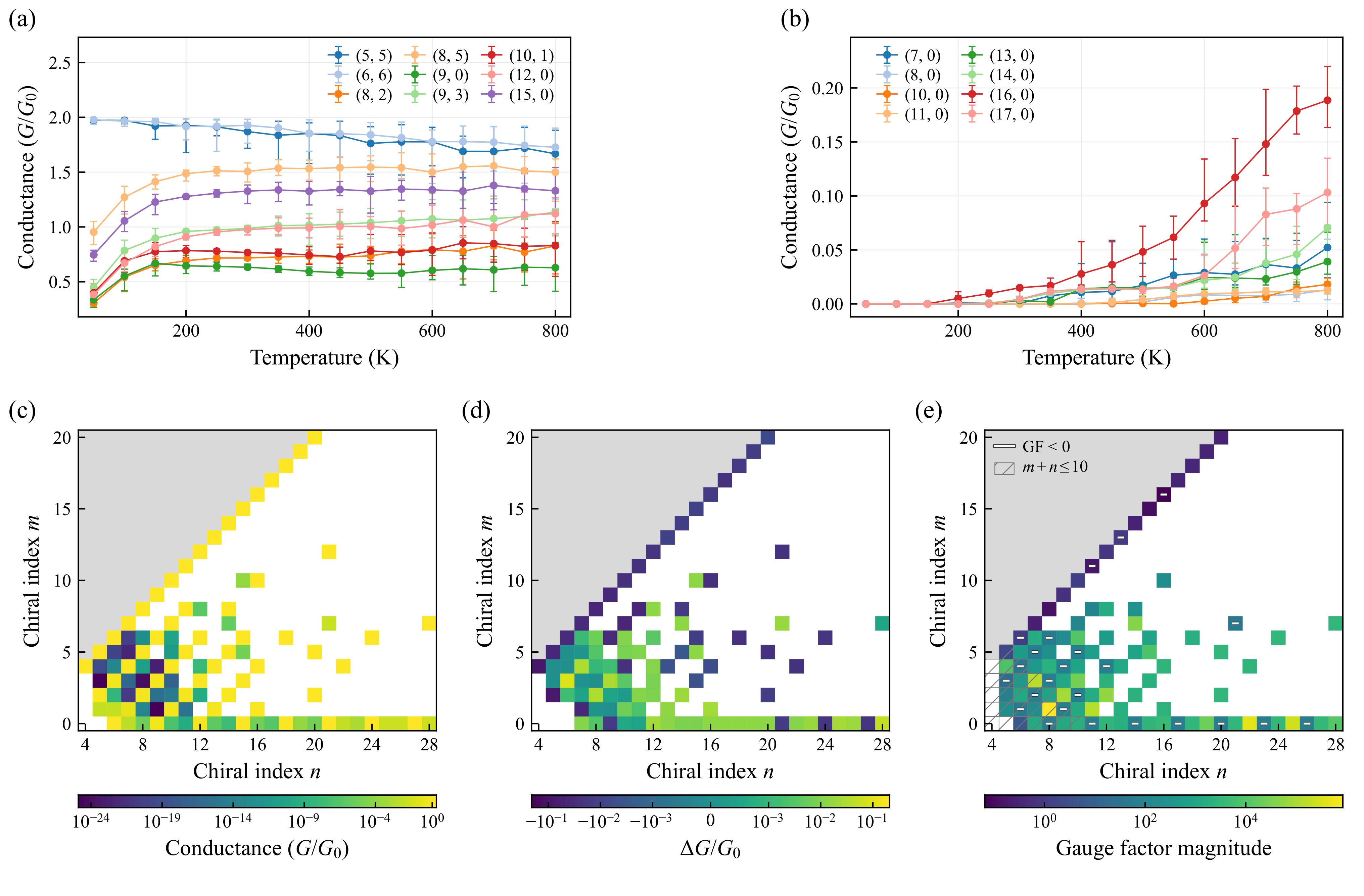}
  \caption{Finite-temperature coherent conductance and room-temperature piezoresistive response across thermal CNT ensembles.  (a) Ensemble-averaged conductance trajectories for nine nominally metallic CNTs and (b) eight semiconducting zigzag CNTs from $50$ to $800\,\mathrm{K}$ across 5422 configurations, where markers denote ensemble means and vertical bars span observed configuration minima and maxima.  (c) Ensemble-mean conductance map at $300\,\mathrm{K}$ across 103 chiralities and (d) finite-temperature conductance shift $\Delta G = \overline{G}(600\,\mathrm{K}) - \overline{G}(300\,\mathrm{K})$ across 100 matched chiralities spanning $-0.1967$ to $+0.2262\,G_0$, plotted on a logarithmic scale in (c) and a symmetric logarithmic scale with a $10^{-3}G_0$ linear threshold in (d).  (e) Magnitude and sign distribution of the $300\,\mathrm{K}$, $0\rightarrow +2\%$ finite-strain gauge factor in Eq.~\eqref{eq:finite-strain-gf} across 97 paired chiralities on a logarithmic color scale, where white horizontal bars mark negative responses with $GF_{0\rightarrow 2\%}<0$ and hatching identifies ultrasmall-diameter cells satisfying $m+n\le 10$.  Maps in (c--e) span $4\le n\le 28$ and $0\le m\le 20$ using 10--20 thermal configurations per state, with gray shading for $m>n$, white cells for unsampled chiralities, and $G_0=2e^2/h$.}
  \label{fig:temperature}
  \label{fig:gauge-factor}
\end{figure*}

In gapless armchair tubes $(5,5)$ and $(6,6)$, mean conductance decreases overall from $50$ to $800\,\mathrm{K}$, dropping from $1.974$ to $1.667\,G_0$ and from $1.978$ to $1.727\,G_0$ as thermally excited bond distortions break axial translational symmetry and induce elastic backscattering within the open conducting channels.  By contrast, all seven non-armchair nominal metals $(8,2)$, $(8,5)$, $(9,0)$, $(9,3)$, $(10,1)$, $(12,0)$, and $(15,0)$ in Figure~\ref{fig:temperature}(a), together with all eight semiconducting zigzag chiralities in Figure~\ref{fig:temperature}(b), exhibit higher mean conductance at $800\,\mathrm{K}$ than at $50\,\mathrm{K}$, exemplified by $(9,0)$ rising from $0.336$ to $0.628\,G_0$.  In these gapped tubes, thermal broadening of the Fermi--Dirac derivative $-\partial f/\partial E$ across the band edges activates propagating states faster than elastic lattice disorder degrades them.  Notably, in Figure~\ref{fig:temperature}(b), the family-1 tube $(16,0)$ achieves substantially higher thermal conductance than the larger-diameter family-2 tube $(17,0)$, corroborating the relaxation-induced semiconducting family reversal at finite temperature.

Expanding this thermal competition across chiral space, Figure~\ref{fig:temperature}(c,d) maps the $300\,\mathrm{K}$ ensemble-mean conductance over 103 chiralities alongside the temperature-induced shift $\Delta G = \overline{G}(600\,\mathrm{K}) - \overline{G}(300\,\mathrm{K})$ across 100 matched chiralities, spanning $-0.1967$ to $+0.2262\,G_0$.  Negative $\Delta G$ values concentrate along the $m=n$ armchair diagonal where open ballistic channels experience thermal-disorder scattering without an activation barrier, whereas positive $\Delta G$ values dominate off-diagonal chiral and zigzag regions where finite secondary or primary gaps enable thermally activated conduction.

Finally, pairing $300\,\mathrm{K}$ thermal ensembles at $0\%$ and $+2\%$ axial elongation across 97 chiralities resolves how mechanical deformation and thermal disorder jointly govern room-temperature piezoresistive sensitivity through the resistance-based finite-strain gauge factor
\begin{equation}
  GF_{0\rightarrow 2\%} = \frac{\overline{G}_{0}/\overline{G}_{2\%} - 1}{0.02},
  \label{eq:finite-strain-gf}
\end{equation}
where positive and negative values signify reduced and enhanced conductance under tension, respectively (Figure~\ref{fig:gauge-factor}(e)).  Across the 97 matched pairs, comprising 73 positive and 24 negative responses, armchair tubes remain nearly strain-insensitive between $-0.70$ and $+1.33$, non-armchair remainder-0 and family-1 tubes exhibit positive gauge factors, and family-2 tubes yield negative gauge factors marked by white horizontal bars, while hatched cells with $m+n\le 10$ denote ultrasmall diameters where strong $\sigma$--$\pi$ curvature hybridization perturbs first-order Dirac scaling.  This signed family partition translates the static Dirac-cone strain law of Figure~\ref{fig:strain}(d) directly into finite-temperature device transport\cite{yang1999strain,minot2003strain,cullinan2010sensors}, as tensile elongation widens family-1 gaps and opens strain gaps in non-armchair nominal metals to suppress conductance, narrows family-2 gaps to boost thermally activated transmission, and preserves the symmetry-protected armchair crossing under $300\,\mathrm{K}$ thermal fluctuations (Supporting Information Section~S10).

\endgroup
\section{Discussion and Conclusions}
\label{sec:discussion}

Multi-stage electronic-structure and quantum-transport simulations pose a stringent test for scientific automation, as millielectronvolt-scale numerical drifts across coupled solvers can corrupt device observables without raising runtime exceptions.  By uniting intent-driven DAG synthesis, composable atomic tools, a provenance-linked hybrid HPC harness, and metacognitive control guided by observable-level physical diagnostics, \pilot transforms disconnected first-principles, machine-learning, and Green's function codes into an auditable, self-iterating research loop.  Across the chirality-wide CNT investigation, this closed-loop execution directly links dual-surrogate quality gating, selective reciprocal-space refinement, literature-grounded scaling regression, and boundary-consistent transport orchestration to quantitative physical insight, resolving how chiral symmetry, relaxation-induced bond anisotropy, axial strain, and thermal lattice disorder jointly govern low-dimensional band gaps, coherent conductance, and room-temperature piezoresistive sensitivity.

Beyond the specific CNT campaign, \pilot illustrates a broader architectural trajectory for generalizable scientific agents.  Many domain-specific agents construct self-contained reasoning loops and bespoke interaction shells that rapidly lag behind advances in foundation models and incur heavy maintenance overhead.  By contrast, decoupling the domain substrate from the reasoning host establishes an orthogonal division of labor in which a frontier general-purpose coding agent such as Codex supplies long-horizon planning, code analysis, and interactive workspace control, while the embedded domain layer enforces the physical and operational contracts that general models cannot guarantee on their own.  These domain invariants encompass strongly typed cross-solver interfaces, AST-segmented code and theoretical knowledge, idempotent hybrid HPC execution with parallel submission, result collection, and workflow resumption, and observable-level diagnostics that intercept silent physical failures.  Embedding this scientific layer natively as a serverless Codex plugin alongside standardized MCP service access ensures forward-compatible capability inheritance, whereby improvements in general-purpose agent reasoning translate immediately into stronger scientific workflows without sacrificing numerical rigor.  At the same time, our verified tasks delineate a clear boundary between autonomous execution and expert oversight, showing that while multi-code orchestration, sampling convergence, boundary synchronization, and scaling regression can be closed autonomously, foundational physical modeling choices such as exchange-correlation functionals, pseudopotentials, basis completeness, and electronic-correlation approximations remain anchored in human domain judgment.

Interpreting the quantitative CNT relationships established here likewise requires recognizing the physical scope of the underlying multi-scale formulation.  Grounding the DeePMD and DeePTB-E3 surrogates on semilocal atomic-orbital DFT provides a self-consistent single-particle baseline across chirality, deformation, and thermal disorder, yet excludes many-body quasiparticle and excitonic corrections that enlarge optical and transport gaps in low-dimensional carbon systems.  Within this single-particle framework, the finite-domain band-gap regressions provide millielectronvolt-accurate interpolations across the sampled diameter windows rather than asymptotic infinite-diameter laws, as their constant terms absorb finite-range series truncation, relaxation-induced bond anisotropy, and numerical discretization rather than enforcing the gapless graphene limit.  Similarly, in the six-principal-layer device calculations, the semiconducting tunneling decay parameters reflect coherent evanescent attenuation across a fixed nanometer-scale channel length, while the quasi-static thermal-ensemble Landauer formalism captures elastic backscattering from thermal lattice distortions alongside Fermi-broadening carrier activation in the ballistic and quasi-ballistic regime.  Extending device lengths well beyond the acoustic- and optical-phonon mean free paths at elevated temperatures will require augmenting coherent Green's function transport with explicit inelastic electron--phonon self-energies.

Despite these well-defined approximations, the methodological blueprint demonstrated here is not restricted to carbon nanotubes.  Any multi-scale materials or device problem in which near-Fermi observables depend sensitively on reciprocal-space resolution, structural relaxation, interfacial matching, and thermal or mechanical perturbations faces analogous silent-failure bottlenecks across heterogeneous solvers.  Coupling equivariant electronic Hamiltonians, machine-learning interatomic potentials, and modular quantum-transport solvers within a host-decoupled, diagnostic-driven agent substrate provides an extensible path toward automated, reproducible investigations of transition-metal dichalcogenide nanotubes and nanoribbons, twisted moir\'e heterostructures, defective semiconductor interfaces, and gate-controlled nanoelectronic transistors.

\FloatBarrier

\section*{Data Availability Statement}
The \pilot source code, trained DeePMD and DeePTB-E3 model checkpoints, calculation inputs, supporting datasets, and Video~S1 are publicly available in the project repository at \url{https://github.com/DeePTB-Lab/dptb-pilot}.

\begin{suppinfo}
CNT dataset constructions and scan conventions (Section~S1); DeePMD and DeePTB-E3 model configurations, energy/force, phonon, and band-structure validations, band-gap regression diagnostics, and structural-relaxation analyses (Sections~S2--S9, Figures~S1--S6, and Tables~S1--S5); quantum-transport sampling protocols and conductance fits (Section~S10); agent deployment architecture, persisted artifact schema, and sanitized closed-loop execution traces (Sections~S11 and S12 and Tables~S6--S8); and description of Video~S1 introducing \pilot and two practical demonstrations (Section~S13) (PDF).
\end{suppinfo}

\section*{Author Information}
\subsection*{Author Contributions}
Q.G. conceived, designed, and led the project.  K.X. co-supervised the research.  Y.Y. and Q.G. designed and developed the \pilot framework.  J.Z., Z.Z., and Q.G. developed and optimized the underlying \dptb and DPNEGF methodologies.  Y.Y. performed the calculations and data analyses.  G.W. contributed to the analysis of strain-dependent physical properties.  Y.Y. and Q.G. wrote the manuscript.  All authors commented on and approved the final version of the manuscript.

\subsection*{Notes}
The authors declare no competing financial interest.

\begin{acknowledgement}
This work was supported by the Advanced Materials--National Science and Technology Major Project (No.~2025ZD0618401), the National Natural Science Foundation of China (No.~12504285), and the Basic Research Program of Jiangsu (No.~BK20250472).  Computations were performed on the supercomputing system in the Supercomputing Center of the University of Science and Technology of China (USTC).  Large language model reasoning within \pilot, including OpenAI Codex and GPT models, together with the DeePMD and DeePTB-E3 machine-learning surrogates, forms an integral part of the research methodology evaluated in this study, as documented in the Methods and Results sections.  During the preparation of this manuscript, the authors used GPT (OpenAI) and Gemini (Google) for English language polishing; all computational workflows, physical simulations, numerical datasets, and scientific conclusions were verified by the authors, who reviewed and edited all content and accept full responsibility for the published material.
\end{acknowledgement}

\bibliography{references}

@article{feng2026agentic,
  author = {Feng, Bin and Walther, Peter and Zhang, Lei-Li and Coyle, Reid A. and Kim, Seongmin and Mandal, Abhijoy and Zhang, Zi-Jian and Papidocha, Sven M. and Kelmanson, Anna and Segura, David Ming and Thakur, Saumya and Pal, Shyam Chand and Bernales, Varinia and Gao, Wen-Hao and Yang, Xin and Cong, Le and Schwaller, Philippe and Aspuru-Guzik, Al{\'a}n and Zheng, Zhi-Ling},
  title = {Agentic {AI} systems for scientific discovery},
  journal = {Nature Reviews Methods Primers},
  volume = {6},
  pages = {81},
  year = {2026},
  doi = {10.1038/s43586-026-00534-y}
}

@article{li2026agentic,
  author = {Li, Chengbo and Ran, Nian and Liu, Jianjun},
  title = {Agentic material science},
  journal = {Journal of Materials Informatics},
  volume = {6},
  pages = {10},
  year = {2026},
  doi = {10.20517/jmi.2025.87}
}

@article{boiko2023coscientist,
  author = {Boiko, Daniil A. and MacKnight, Robert and Kline, Ben and Gomes, Gabe},
  title = {Autonomous chemical research with large language models},
  journal = {Nature},
  volume = {624},
  pages = {570--578},
  year = {2023},
  doi = {10.1038/s41586-023-06792-0}
}

@article{bran2024chemcrow,
  author = {Bran, Andres M. and Cox, Sam and Schilter, Oliver and Baldassari, Carlo and White, Andrew D. and Schwaller, Philippe},
  title = {Augmenting large language models with chemistry tools},
  journal = {Nature Machine Intelligence},
  volume = {6},
  pages = {525--535},
  year = {2024},
  doi = {10.1038/s42256-024-00832-8}
}

@article{kang2024chatmof,
  author = {Kang, Yeonghun and Kim, Jihan},
  title = {{ChatMOF}: an artificial intelligence system for predicting and generating metal-organic frameworks using large language models},
  journal = {Nature Communications},
  volume = {15},
  pages = {4705},
  year = {2024},
  doi = {10.1038/s41467-024-48998-4}
}

@article{ghafarollahi2025atomagents,
  author = {Ghafarollahi, Alireza and Buehler, Markus J.},
  title = {Automating alloy design and discovery with physics-aware multimodal multiagent {AI}},
  journal = {Proceedings of the National Academy of Sciences},
  volume = {122},
  pages = {e2414074122},
  year = {2025},
  doi = {10.1073/pnas.2414074122}
}

@article{zou2025elagente,
  author = {Zou, Yunheng and Cheng, Austin H. and Aldossary, Abdulrahman and Bai, Jiaru and Leong, Shi Xuan and Campos-Gonzalez-Angulo, Jorge Arturo and Choi, Changhyeok and Ser, Cher Tian and Tom, Gary and Wang, Andrew and Zhang, Zijian and Yakavets, Ilya and Hao, Han and Crebolder, Chris and Bernales, Varinia and Aspuru-Guzik, Al{\'a}n},
  title = {{El Agente}: An autonomous agent for quantum chemistry},
  journal = {Matter},
  volume = {8},
  pages = {102263},
  year = {2025},
  doi = {10.1016/j.matt.2025.102263}
}

@article{vriza2026lammpsagents,
  author = {Vriza, Aikaterini and Kornu, Uma and Koneru, Aditya and Chan, Henry and Sankaranarayanan, Subramanian K. R. S.},
  title = {Multi-agentic {AI} framework for end-to-end atomistic simulations},
  journal = {Digital Discovery},
  volume = {5},
  pages = {440--452},
  year = {2026},
  doi = {10.1039/d5dd00435g}
}

@article{rothfarb2026catalyst,
  author = {Rothfarb, Samuel William and Davis, Megan Christina and Matanovic, Ivana and Li, Baikun and Holby, Edward F. and Kort-Kamp, Wilton Junior de Melo},
  title = {Hierarchical Multi-agent Large Language Model Reasoning for Autonomous Heterogeneous Catalyst Discovery},
  journal = {npj Computational Materials},
  volume = {12},
  pages = {309},
  year = {2026},
  doi = {10.1038/s41524-026-02139-1}
}

@article{liu2026masgent,
  author = {Liu, Guangchen and Yang, Songge and Zhong, Yu},
  title = {Masgent: an {AI}-assisted materials simulation agent},
  journal = {Digital Discovery},
  volume = {5},
  pages = {2151--2171},
  year = {2026},
  doi = {10.1039/d6dd00043f}
}

@article{liu2025vaspilot,
  author = {Liu, Jiaxuan and Zhu, Tiannian and Ye, C. and Fang, Z. and Weng, H. and Wu, Q.},
  title = {{VASPilot}: {MCP}-facilitated multi-agent intelligence for autonomous {VASP} simulations},
  journal = {Chinese Physics B},
  volume = {34},
  pages = {117106},
  year = {2025},
  doi = {10.1088/1674-1056/ae0681}
}

@article{miao2026paper2agent,
  author = {Miao, Jiacheng and Davis, Joe R. and Zhang, Yaohui and Pritchard, Jonathan K. and Zou, James},
  title = {Reimagining research papers as interactive and reliable {AI} agents},
  journal = {Nature},
  volume = {658},
  pages = {1272--1280},
  year = {2026},
  doi = {10.1038/s41586-026-11044-y}
}

@article{ding2026openclaw,
  author = {Ding, Mingwei and Huang, Chen and Hu, Yibo and Li, Yifan and Lu, Zitian and Yu, Xingtai and Zhang, Duo and Zhai, Wenxi and Zhu, Tong and Gu, Qiangqiang and Zeng, Jinzhe},
  title = {Automating Computational Chemistry Workflows via {OpenClaw} and Domain-Specific Skills},
  journal = {Journal of Chemical Theory and Computation},
  volume = {22},
  pages = {5919--5929},
  year = {2026},
  doi = {10.1021/acs.jctc.6c00622}
}

@misc{deng2026atomisticskills,
  author = {Deng, Bowen and Li, Bohan and Cox, Matthew and Chun, Hoje and Nam, Juno and Lyssenko, Artur and Edamadaka, Sathya and Ruza, Jurgis and Du, Xiaochen and Segal, Nofit and Diaz Sanchez, Jesus and Xie, Mingrou and Perez, Ty and Yao, Yu and Steiner, Miguel and Majumdar, Sauradeep and Musgrave, III, Charles B. and Chandra, Anirban and Patra, Abhirup and Hohl, Detlef and Coley, Connor W. and Li, Ju and G{\'o}mez-Bombarelli, Rafael},
  title = {Harnessing {AtomisticSkills} for Agentic Atomistic Research},
  howpublished = {arXiv:2605.24002},
  year = {2026},
  doi = {10.48550/arXiv.2605.24002}
}

@article{meng2026fermilink,
  author = {Meng, Gang and Bocanegra Vargas, Andres Felipe and Ji, Xinwei and Garcia-Gaitan, Federico and Reyes-Osorio, Felipe and Varela-Manjarres, Jalil and Ren, Yafei and Dinpajooh, Mohammadhasan and Nikoli{\'c}, Branislav K. and Li, Tao E.},
  title = {{FermiLink}: An Agent Harness for Multidomain Scientific Simulations},
  journal = {Journal of Chemical Theory and Computation},
  volume = {22},
  pages = {11765--11772},
  year = {2026},
  doi = {10.1021/acs.jctc.6c01808}
}

@article{zhang2026bohrium,
  author = {Zhang, Linfeng and Chen, Siheng and Cai, Yuzhu and Chai, Jingyi and Chang, Junhan and {\latin{et~al.}}},
  title = {{Bohrium + SciMaster}: Building the infrastructure and ecosystem for agentic science at scale},
  journal = {AI Plus},
  volume = {1},
  pages = {100005},
  year = {2026},
  doi = {10.59717/ipj.aiplus.2026.100005}
}

@article{swanson2025virtuallab,
  author = {Swanson, Kyle and Wu, Wesley and Bulaong, Nash L. and Pak, John E. and Zou, James},
  title = {The {Virtual Lab} of {AI} agents designs new {SARS-CoV-2} nanobodies},
  journal = {Nature},
  volume = {646},
  pages = {716--723},
  year = {2025},
  doi = {10.1038/s41586-025-09442-9}
}

@article{gottweis2026coscientist,
  author = {Gottweis, Juraj and Weng, Wei-Hung and Daryin, Alexander and Tu, Tao and Palepu, Anil and {\latin{et~al.}}},
  title = {Accelerating scientific discovery with {Co-Scientist}},
  journal = {Nature},
  volume = {655},
  pages = {487--496},
  year = {2026},
  doi = {10.1038/s41586-026-10644-y}
}

@article{lu2026aiscientist,
  author = {Lu, Chris and Lu, Cong and Lange, Robert Tjarko and Yamada, Yutaro and Hu, Shengran and Foerster, Jakob and Ha, David and Clune, Jeff},
  title = {Towards end-to-end automation of {AI} research},
  journal = {Nature},
  volume = {651},
  pages = {914--919},
  year = {2026},
  doi = {10.1038/s41586-026-10265-5}
}

@misc{novikov2025alphaevolve,
  author = {Novikov, Alexander and V{\~u}, Ng{\^a}n and Eisenberger, Marvin and Dupont, Emilien and Huang, Po-Sen and Wagner, Adam Zsolt and Shirobokov, Sergey and Kozlovskii, Borislav and Ruiz, Francisco J. R. and Mehrabian, Abbas and Kumar, M. Pawan and See, Abigail and Chaudhuri, Swarat and Holland, George and Davies, Alex and Nowozin, Sebastian and Kohli, Pushmeet and Balog, Matej},
  title = {{AlphaEvolve}: A coding agent for scientific and algorithmic discovery},
  howpublished = {arXiv:2506.13131},
  year = {2025},
  doi = {10.48550/arXiv.2506.13131}
}

@inproceedings{zhang2026darwingodel,
  author = {Zhang, Jenny and Hu, Shengran and Lu, Cong and Lange, Robert Tjarko and Clune, Jeff},
  title = {{Darwin G{\"o}del Machine}: Open-Ended Evolution of Self-Improving Agents},
  booktitle = {Proceedings of the Fourteenth International Conference on Learning Representations (ICLR)},
  year = {2026},
  url = {https://openreview.net/forum?id=pUpzQZTvGY}
}

@inproceedings{lewis2020rag,
  author = {Lewis, Patrick and Perez, Ethan and Piktus, Aleksandra and Petroni, Fabio and Karpukhin, Vladimir and Goyal, Naman and Kuttler, Heinrich and Lewis, Mike and Yih, Wen-tau and Rocktaschel, Tim and Riedel, Sebastian and Kiela, Douwe},
  title = {Retrieval-Augmented Generation for Knowledge-Intensive {NLP} Tasks},
  booktitle = {Advances in Neural Information Processing Systems},
  volume = {33},
  pages = {9459--9474},
  year = {2020}
}

@article{zhang2018deep,
  author = {Zhang, Linfeng and Han, Jiequn and Wang, Han and Car, Roberto and E, Weinan},
  title = {Deep Potential Molecular Dynamics: A Scalable Model with the Accuracy of Quantum Mechanics},
  journal = {Physical Review Letters},
  volume = {120},
  pages = {143001},
  year = {2018},
  doi = {10.1103/PhysRevLett.120.143001}
}

@article{gu2024deeptb,
  author = {Gu, Qiangqiang and Zhouyin, Zhanghao and Pandey, Shishir Kumar and Zhang, Peng and Zhang, Linfeng and E, Weinan},
  title = {Deep learning tight-binding approach for large-scale electronic simulations at finite temperatures with ab initio accuracy},
  journal = {Nature Communications},
  volume = {15},
  pages = {6772},
  year = {2024},
  doi = {10.1038/s41467-024-51006-4}
}

@article{zou2025dpnegf,
  author = {Zou, Jijie and Zhouyin, Zhanghao and Lin, Dongying and Huang, Yike and Zhang, Linfeng and Hou, Shimin and Gu, Qiangqiang},
  title = {Deep Learning Accelerated Quantum Transport Simulations in Nanoelectronics: From Break Junctions to Field-Effect Transistors},
  journal = {npj Computational Materials},
  volume = {11},
  pages = {375},
  year = {2025},
  doi = {10.1038/s41524-025-01853-6}
}

@article{ijima1991helical,
  author = {Iijima, Sumio},
  title = {Helical Microtubules of Graphitic Carbon},
  journal = {Nature},
  volume = {354},
  pages = {56--58},
  year = {1991},
  doi = {10.1038/354056a0}
}

@article{hamada1992new,
  author = {Hamada, Noriaki and Sawada, Shin-ichi and Oshiyama, Atsushi},
  title = {New One-Dimensional Conductors: Graphitic Microtubules},
  journal = {Physical Review Letters},
  volume = {68},
  pages = {1579--1581},
  year = {1992},
  doi = {10.1103/PhysRevLett.68.1579}
}

@book{saito1998physical,
  author = {Saito, R. and Dresselhaus, G. and Dresselhaus, M. S.},
  title = {Physical Properties of Carbon Nanotubes},
  publisher = {Imperial College Press},
  note = {Distributed by World Scientific},
  year = {1998},
  doi = {10.1142/p080}
}

@article{kane1997size,
  author = {Kane, C. L. and Mele, E. J.},
  title = {Size, Shape, and Low Energy Electronic Structure of Carbon Nanotubes},
  journal = {Physical Review Letters},
  volume = {78},
  pages = {1932--1935},
  year = {1997},
  doi = {10.1103/PhysRevLett.78.1932}
}

@article{yang1999strain,
  author = {Yang, Liu and Anantram, M. P. and Han, Jie and Lu, J. P.},
  title = {Band-gap change of carbon nanotubes: Effect of small uniaxial and torsional strain},
  journal = {Physical Review B},
  volume = {60},
  pages = {13874--13878},
  year = {1999},
  doi = {10.1103/PhysRevB.60.13874}
}

@article{minot2003strain,
  author = {Minot, E. D. and Yaish, Yuval and Sazonova, Vera and Park, Ji-Yong and Brink, Markus and McEuen, Paul L.},
  title = {Tuning Carbon Nanotube Band Gaps with Strain},
  journal = {Physical Review Letters},
  volume = {90},
  pages = {156401},
  year = {2003},
  doi = {10.1103/PhysRevLett.90.156401}
}

@article{cullinan2010sensors,
  author = {Cullinan, Michael A. and Culpepper, Martin L.},
  title = {Carbon nanotubes as piezoresistive microelectromechanical sensors: Theory and experiment},
  journal = {Physical Review B},
  volume = {82},
  pages = {115428},
  year = {2010},
  doi = {10.1103/PhysRevB.82.115428}
}

@article{huang2025atlas,
  author = {Huang, Ju and Zhao, Shu and Gao, Junfeng and Xiang, Rong and Li, Wenbin},
  title = {An Atlas of Chirality-Dependent Electronic Structures of {MoS$_2$} Nanotubes from Deep Learning},
  journal = {ACS Nano},
  volume = {20},
  pages = {565--574},
  year = {2026},
  doi = {10.1021/acsnano.5c14194}
}

@misc{moreau2013prov,
  author = {Moreau, Luc and Missier, Paolo},
  title = {{PROV-DM}: The {PROV} Data Model},
  howpublished = {W3C Recommendation},
  year = {2013},
  url = {https://www.w3.org/TR/prov-dm/}
}

@article{kleiner2001bandgaps,
  author = {Kleiner, Alex and Eggert, Sebastian},
  title = {Band gaps of primary metallic carbon nanotubes},
  journal = {Physical Review B},
  volume = {63},
  pages = {073408},
  year = {2001},
  doi = {10.1103/PhysRevB.63.073408}
}

@article{brandbyge2002method,
  author = {Brandbyge, Mads and Mozos, Juan Luis and Ordejon, Pablo and Taylor, Jeremy and Stokbro, Kurt},
  title = {Density-Functional Method for Nonequilibrium Electron Transport},
  journal = {Physical Review B},
  volume = {65},
  pages = {165401},
  year = {2002},
  doi = {10.1103/PhysRevB.65.165401}
}

@article{zhang2020dpgen,
  author = {Zhang, Yuzhi and Wang, Haidi and Chen, Weijie and Zeng, Jinzhe and Zhang, Linfeng and Wang, Han and E, Weinan},
  title = {{DP-GEN}: A Concurrent Learning Platform for the Generation of Reliable Deep Learning Based Potential Energy Models},
  journal = {Computer Physics Communications},
  volume = {253},
  pages = {107206},
  year = {2020},
  doi = {10.1016/j.cpc.2020.107206}
}

@article{chen2016abacus,
  author = {Chen, Mohan and Guo, G.-C. and He, Lixin},
  title = {{ABACUS}: Atomic-Orbital Based Ab-Initio Computation at {USTC}},
  journal = {Computer Physics Communications},
  volume = {204},
  pages = {73--86},
  year = {2016},
  doi = {10.1016/j.cpc.2016.01.003}
}

\end{document}